%% file: _trap_stab-f.tex
\documentclass[fleqn,11pt]{article}
\usepackage[utf8]{inputenc}
\usepackage[T1]{fontenc}
\usepackage{amsmath,amssymb}
\usepackage{graphicx}
\usepackage{booktabs}
\usepackage[colorlinks=true,linkcolor=blue,citecolor=blue,urlcolor=blue]{hyperref}

\input preamble.tex

\def\rf{\eqref}
\def\besub{\begin{subequations}}
\def\esub{\end{subequations}}

\def\sph{spherically symmetric}
\def\ssph{static, spherically symmetric}

\def\wh{wormhole}

\def\pb{perturbation}
\def\pbs{perturbations}

\def\mN{_\mu^\nu}

\def\R{{\mathbb R}}
\def\S{{\mathbb S}}
\def\Strans{\S_{\rm trans}}
\def\Veff{V_{\rm eff}}
\def\cP{{\mathcal P}}
\newcommand{\sq}{\sqrt{15}}
\def\da{\delta\alpha}
\def\db{\delta\beta}
\def\df{\delta\phi}
\def\dg{\delta\gamma}
\usepackage{color}

\begin{document}
\onecol
\thispagestyle{empty}

\Title{Stability of wormholes and black universes supported by trapped ghosts}

\Aunames{Kirill A. Bronnikov$^{a,b,c,1}$ and Rustam Ibadov$^{d,2}$}

\Addresses{\small
\adr a {Center of Gravitation and Fundamental Metrology, Rostest, 
		Ozyornaya ul. 46, Moscow 119361, Russia}
\adr b {Institute of Gravitation and Cosmology, RUDN University, 
		ul. Miklukho-Maklaya 6, Moscow 117198, Russia}
\adr c {National Research Nuclear University ``MEPhI'', Kashirskoe sh. 31, Moscow 115409, Russia}
\adr d {Department of Theoretical Physics and Quantum Electronics, Institute of Engineering Physics,\\
	 	Samarkand State University, Samarkand 140104, Uzbekistan}
	 	}


\Abstract
   {We study the linear stability under spherically symmetric (monopole) perturbations for 
   wormholes and black holes supported by a ``trapped ghost,'' a scalar field that is phantom 
   only in a strong-field region and canonical elsewhere. It was previously conjectured that 
   transition surfaces $\Strans$ between regions of phantom and canonical scalar field behavior
   can play a stabilizing role. The present paper verifies this conjecture using as an example a
   family of solutions of GR with the spherical radius $r(x)=(x^2+1)/\sqrt{x^2+3}$ ($x$ is the
   so-called quasiglobal radial coordinate). The solution is parametrized by the Schwarzschild 
   mass $m$, at $m=0$ it describes a symmetric twice asymptotically flat wormhole, at $m <0$ 
   a wormhole with an AdS far end, and at $m >0$ a black universe, that is, a black hole with an 
   expanding asymptotically de Sitter universe instead of a singularity inside. 
   We derive a gauge-invariant master equation for perturbations, using as a tool the gauge 
   $\delta\phi=0$; this equation contains no wall-like singularity at the throat, and the throat
   radius changing (``breathing'') modes are included into consideration automatically.
   By contrast, the surfaces $\Strans$ are singular points of the master equation, where finiteness 
   of the perturbations selects a single regular solution. The overall stability problem then
   splits into boundary-value sub-problems in regions separated by surfaces $\Strans$, and a 
   physically admissible growing mode exists only if all sub-problems share the corresponding 
   eigenvalue. Most of the sub-problems under study do have growing modes, including the throat 
   mode in the ghost region. However, they have no common eigenvalues for the symmetric
   ($m=0$) wormhole as well as asymmetric ones in the considered range $<-1< m<0$; 
   these wormholes are thus linearly stable.
   For black universes ($m>0$) with $\Strans$ in the domain of outer communication, an
   exponentially growing mode exists only at a special value of $m$, and no linearly growing
   modes have been found. Black universes in which both surfaces $\Strans$ (and the whole
   phantom region) are hidden beyond the horizon are unstable at all $m$.
}

\email 1 {kb20@yandex.ru}
\email 2 {ibrustam@samdu.uz}

\section{Introduction}

  Static traversable Lorentzian wormholes in general relativity (GR) are well known to require,
  as a source, so-called exotic matter that violates the null energy condition (NEC) at least near 
  the throat \cite{MT88,HV97}. With a minimally coupled scalar field as a source, this means 
  the necessity of a phantom (ghost) field with negative kinetic energy, as taken, e.g., in the 
  Ellis-Bronnikov \wh\ solution with a massless scalar \cite{Ellis73,Br73}. The same is true for 
  regular black holes without a center, in particular, for black universes, in which a distant 
  observer sees a black hole while an explorer crossing the horizon finds, instead of a singularity, 
  an expanding Kantowski--Sachs universe, asymptotically de Sitter at late times 
  \cite{BF06,BMD07}, and in widely discussed black-bounce 
  space-times with two flat asymptotic regions \cite{SV19} sourced by a combination of scalar 
  and nonlinear electromagnetic fields \cite{kb-rahul22}.
  
  Since phantom matter is not observed in our weak-field environment, it was suggested
  \cite{BS10} that a scalar field may be phantom only in a strong-field region, for example, near 
  a \wh\ throat, and canonical elsewhere, thus behaving as a ``trapped ghost.'' This is achieved 
  by writing the kinetic term in the scalar field Lagrangian as $2h(\phi)\phi^\mu\phi_\mu$, where 
  $h(\phi)$ can change its sign. Examples of wormhole and black-universe solutions of this kind 
  were obtained in \cite{BS10,BD11,BK15}, and their general properties were reviewed in 
  \cite{BR-Particles}.

  The stability issue is of utmost importance for such configurations as for any others: an object 
  that is unstable on a short time scale has no chance to exist in the real Universe.   
  Stability studies, in particular, for \ssph\ solutions with scalar sources in metric theories of 
  gravity, are most generally reduced to spectral problems for the Schr\"odinger-like equation
\beq                \label{Schr}
		d^2 Y/d z^2 + \big[\omega^2 - V_{\rm eff}(z)\big]\,Y =0, 
\eeq		
  where $Y(z)$ describes the relevant \pb\ mode, $z$ is the so-called ``tortoise'' radial 
  coordinate, and $V_{\rm eff}(z)$ is an effective potential. The eigenvalue $\omega^2$ to be 
  found is the squared frequency (it has real values as long as the boundary-value problem is 
  self-adjoint), so that $\omega^2 \leq 0$ means that the \pb\ can grow in time either
  exponentially ($\sim \e^{\kappa t}, \ \kappa = |\omega|$) if $\omega^2 < 0$ or 
  linearly if $\omega^2 = 0$. Moreover, for solutions with scalar fields, one often considers only
  radial (monopole) \pbs\ since $V_{\rm eff}$ for them does not contain a centrifugal barrier that 
  raises the whole spectrum. Therefore monopole modes look most promising to reveal 
  an instability, if any, and only if a solution proves to be radially stable, it becomes of interest 
  to analyze its higher-multipole \pbs. It should also be noticed that, for monopole \pbs, 
  scalar fields are the only dynamic degrees of freedom.
 
  Wormholes and regular black holes supported by a phantom scalar (for which $h\equiv -1$) 
  are known to be unstable under radial perturbations \cite{GGS09a,GGS09c,BFZ11,BKZ12}. 
  The instability is caused by a \pb\ mode that changes the throat radius. However, it happens that
  in the simplest perturbation gauge $\delta\beta=0$ (fixed spherical radius), this mode is lost 
  because the effective potential has a wall shaped $\Veff\approx 2/z^2$ at the throat $z=0$ 
  \cite{BFZ11,BR-Particles}. This mode was found to be recovered by a Darboux transformation 
  (S-deformation) applied to \eq \rf{Schr} \cite{GGS09a,BFZ11,BKZ12,BR-Particles} that removes the
  pole of $\Veff$ at $z=0$. However, a recent stability analysis of Simpson--Visser black bounces 
  in \cite{BIK-SV} has shown that this procedure can create nonphysical poles of $\Veff$ away 
  from the throat. 
  
  In a more general context, Darboux transformations \cite{Darboux1882} are only known to be
  isospectral as long as $\Veff(z)$ is regular \cite{Cooper1995, Glampedakis2017}, 
  while in the cases of interest for us, on one hand, $\Veff(z)$ has a pole, 
  and on the other, the transformation itself is used to reveal a previously hidden mode, thus
  violating isospectrality. It means that, even though such transformations 
  have been used to obtain physically meaningful results in \cite{GGS09a,GGS09c,BFZ11,BKZ12},
  they cannot be regarded as quite a reliable tool in stability studies.  
  Therefore, in \cite{BIK-SV}, a more reliable gauge-invariant formulation of the problem 
  was used, following Cremona, Pizzocchero and Sarbach (CPS) \cite{CPS20} and leading 
  to solutions regular at the throat from the outset.

  Trapped-ghost configurations add one more kind of singular surfaces of $\Veff$: these are
  transition surfaces $\Strans$ at which $h=0$. The effective potential forms there an
  infinitely deep well shaped  $\Veff \approx -1/(4z^2)$, and finiteness of perturbations on 
  $\Strans$ becomes an additional constraint \cite{BR-Particles,Br-Lobo17}. It was 
  conjectured in \cite{BR-Particles} that these surfaces can play a stabilizing role because 
  they require a common eigenvalue of different boundary-value problems posed on the 
  two sides of $\Strans$. It was also conjectured that for some black-universe parameters
  there can emerge a common eigenvalue $\omega=0$ of such two problems, corresponding 
  to perturbations growing linearly in time.

  The present paper verifies these conjectures using as an example the family of trapped-ghost 
  configurations described in \cite{BK15,BR-Particles}. Our main points are as follows.
\begin{enumerate}
\item 
	 For an arbitrary kinetic function $h(\phi)$ we derive a single gauge-invariant master
	 equation, Eq.\,(\ref{master}), for spherical perturbations, using the gauge $\delta\phi=0$
	 as a tool. Its weight function and potential are given in a closed form in terms of the 
	 metric coefficients. It generalizes the CPS-type equation of \cite{BIK-SV} and reproduces 
	 the effective potential of \cite{BR-Particles} in proper variables.
\item 
	At a throat the solution to the master equation is smooth, so no Darboux transformation 
	is needed. At surfaces $\Strans$ where $h=0$ there exists a logarithmic solution that 
	must be excluded, leading to boundary conditions imposed on such surfaces. 
\item 
	A viable global perturbation must be composed of solutions obtained in sub-ranges 
	separated by surfaces $\Strans$. A growing mode therefore exists only if all 
	sub-problems have a corresponding common eigenvalue.
\item 
	We numerically compute all relevant spectra for the symmetric wormhole (mass $m=0$),
	asymmetric wormholes ($m<0$) and black universes ($m>0$) with different positions of 
	the horizon. We find common eigenvalues leading to an instability only at an isolated
	special value of $m$ for black universes, and also conclude an instability in the
	range of $m$ without $\Strans$, hence with only one boundary-value problem for \pbs.
\end{enumerate}

  The paper is organized as follows. Section~\ref{sec:static} recalls the field equations and 
  trapped-ghost solutions. In Section~\ref{sec:pert} we derive the master equation and analyze 
  its singular points. In Section~\ref{sec:bvp} we formulate the boundary-value problems and 
  the criterion for a global mode, and in Sec.~\ref{sec:num} describe the numerical method
  used. Section~\ref{sec:results} summarizes the results, and Sec.~\ref{sec:concl} contains a
  discussion.

\section{Field equations and trapped-ghost solutions} \label{sec:static}

  We consider GR with a minimally coupled scalar field with the action \cite{BR-Particles}
\beq   
	S=\frac12\int\sqrt{-g}\,d^4x\,\Big[R+2h(\phi)g^{\mu\nu}\phi_{,\mu}\phi_{,\nu}-2V(\phi)\Big],
		\label{action}
\eeq   
  in units $8\pi G=c=1$, with the signature $(+,-,-,-)$ and the sign conventions of
  \cite{BR-Particles}. A canonical field has $h>0$ and a phantom one $h<0$. The stress-energy
  tensor of the scalar field is
\beq   
		T_\mu^\nu=h(\phi)\big[2\phi_\mu\phi^\nu-\delta_\mu^\nu\phi_\alpha\phi^\alpha\big]+		
		\delta_\mu^\nu V(\phi).                    \label{SET}
\eeq   
  For a general static, spherically symmetric metric we use the quasiglobal radial coordinate $x$, 
  such that
\beq   
		d s^2=A(x)d t^2-\frac{d x^2}{A(x)}-r^2(x)d\Omega^2,  \qq   \label{metric}
		d\Omega^2 = d\theta^2 + \sin^2\theta\,d\varphi^2.
\eeq   
  In terms of the general expression with an arbitrary radial coordinate $u$,
\beq                                 \label{ds-u}  
  		d s^2=e^{2\gamma}d t^2-e^{2\alpha}d u^2-e^{2\beta}d\Omega^2,
\eeq  		
  we thus have $e^{2\gamma}=e^{-2\alpha}=A$ and $e^\beta=r$. The field equations reduce to 
  \cite{BR-Particles}
\begin{subequations}\label{static}
\begin{align}
		2(Ar^2h\phi')'-Ar^2h'\phi'&=r^2V_\phi,    \label{st-a}
	\\
		(A'r^2)'&=-2r^2V, \label{st-b}
	\\
		r''/r & =-h(\phi)\phi'^2, \label{st-c}
	\\
		A(r^2)''-r^2A'' &=2, \label{st-d}
	\\
		-1+A'rr'+Ar'^2 &=r^2(hA\phi'^2-V), \label{st-e}
\end{align}
\end{subequations}
  where the prime denotes $d/d x$, and $V_\phi = dV/d\phi$. Equation (\ref{st-d}) is integrated 
  giving
\beq   
		B'(x)\equiv\bigg(\frac{A}{r^2}\bigg)'=\frac{2(3m-x)}{r^4},   \label{Bprime}
\eeq   
  where $B(x) := A(x)/r^2(x)$, while the integration constant $m$ is the Schwarzschild 
  mass at $x\to+\infty$ if the metric is assumed to be asymptotically flat there. 

  To obtain a trapped-ghost family of solutions, following \cite{BK15,BR-Particles}, we choose
\beq   
	r(x) = a\frac{x^2/a^2+1}{\sqrt{x^2/a^2+3}} = \frac{x^2+1}{\sqrt{x^2+3}}, \qq
	r(0)=r_0=\frac{1}{\sqrt3}, \qq
	r''(x)=\frac{15-x^2}{(x^2+3)^{5/2}},                      \label{r}
\eeq   
  with an arbitrary length scale $a$, to be taken for unity, $a=1$. The choice \rf{r} corresponds to 
  $n=3$ in \eq (34) of \cite{BR-Particles}. The minimum of $r$ at $x=0$ is a
  throat if located in a static (R-)region ($A(0) > 0$), and a minimum of the radial scale factor 
  (a ``black bounce'') if located in a nonstatic (Kantowski-Sachs) region ($A(0) < 0$). 
  In the intermediate case $A(0)=0$ we have a black universe with a horizon at a minimum 
  of $r(x)$, which may be called a ``black throat''.
  Furthermore, by (\ref{st-c}), we have $h<0$ (a phantom scalar) at $x^2<15$ and $h>0$
  at $x^2>15$, with transition surfaces $\Strans$ at $x = \pm \sq$. 
  
  Integrating (\ref{Bprime}) and requiring asymptotic flatness as $x\to+\infty$, we find 
  \cite{BR-Particles}
\beq   
		B(x)=-\frac{39\pi m}{4}+\frac{26+24x^2+6x^4+3mx(69+100x^2+39x^4)}{6(1+x^2)^3}
		+\frac{39m}{2}\arctan x,\qquad 
		A \equiv Br^2.                                   \label{B}
\eeq   
   Using the freedom of reparametrizing $\phi$, one can take
\beq   
		\phi(x)=\frac{1}{\sqrt3}\arctan\frac{x}{\sqrt3},\qquad 
		\phi'=\frac{1}{x^2+3},\ \then \
		h=\frac{x^2-15}{x^2+1}=\frac{3\tan^2(\sqrt3\phi)-15}{3\tan^2(\sqrt3\phi)+1}, 
		\label{phi-h}
\eeq   
   and the potential $V(x)$ is found from (\ref{st-b}), which gives a long expression 
   (\eq (40) in \cite{BR-Particles}) not to be used in this paper. The field $\phi(x)$ is monotonic 
   along the whole real axis, which is favorable for what follows, allowing us to use the \pb\ 
   gauge $\delta\phi=0$ at all values of $x$.

\begin{figure*}[t]
\centering
\includegraphics[width=0.7\textwidth]{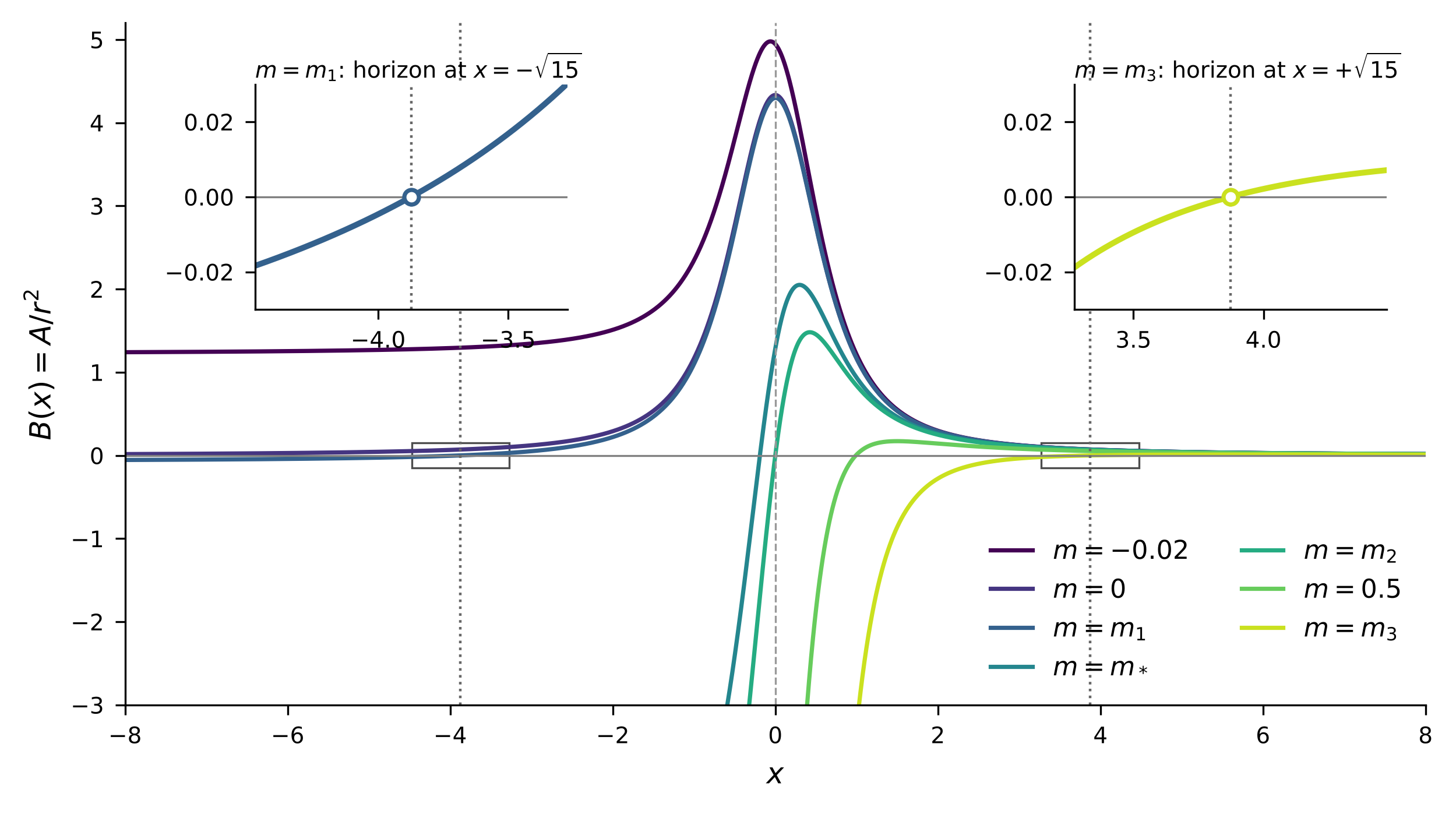}
\caption{\small
  The function $B(x)=A/r^2$, Eq.\,(\ref{B}), for an M-AdS wormhole ($m=-0.02$), the symmetric
  M-M wormhole ($m=0$) and black universes with $m=m_1$, $m_*$, $m_2$, $0.5$ and $m_3$
  [see (\ref{mcrit}) and (\ref{mstar})]. Horizons are zeros of $B(x)$. Dotted lines: transition
  surfaces $x=\pm\sq$; dashed line: $x=0$. The two insets magnify the framed regions near
  $x=-\sq$ and $x=+\sq$, showing the horizons (open circles) at $x_{\rm hor}=-\sq$ for $m=m_1$ 
  and $x_{\rm hor}=+\sq$ for $m=m_3$. Curves leaving the frame are clipped; as $x\to-\infty$,
  $B\to -39\pi m/2$.}
\label{fig:bg}
\end{figure*}

   The far-end asymptotic value $B(-\infty)=-39\pi m/2$ determines the global structure:
\begin{itemize}
\item
	 $m<0$: $B>0$ everywhere, so we have an asymmetric wormhole, flat at $x\to+\infty$ 
	 and anti-de Sitter (AdS) at $x\to-\infty$ (an M-AdS wormhole);
\item 
	$m=0$: a symmetric, twice asymptotically flat (M-M) wormhole with the metric function
	$A=(3x^4+12x^2+13)/[3(x^2+1)(x^2+3)]$ and $A(0)=13/9$;
\item 
	$m>0$: a black universe with a single simple horizon at $x=x_{\rm hor}$, defined by $B(x_{\rm hor})=0$; 
	the region $x<x_{\rm hor}$ is a Kantowski--Sachs cosmology tending to de Sitter at late times.
\end{itemize}
    For black universes, the structure of the static region $x>x_{\rm hor}$ depends on the position of
   $x_{\rm hor}$ relative to the throat $x=0$ and to the transition surfaces $x=\pm\sq$. This gives
   three critical masses:
\beq   
	m_1\simeq0.0011538,\qquad 
	m_2=\frac{52}{117\pi}\simeq0.1414711,\qquad 
	m_3\simeq1.9160200,                                                  \label{mcrit}
\eeq   
  defined by $x_{\rm hor}=-\sq$, $x_{\rm hor}=0$ and $x_{\rm hor}=+\sq$, respectively. The value of $m_2$ 
  corresponds to $A(0)=0 = r_0^2 B(0) = (52-117\pi m)/36$, the case of a ``black throat.''
  The resulting four types of black universes are listed in Table~\ref{tab:classes}. 
  Figure~\ref{fig:bg} shows $B(x)$ for representative values of $m$.

\section{Perturbations: a gauge-invariant master equation}\label{sec:pert}
\subsection{Perturbation equations}

  Consider small spherically symmetric perturbations of a static solution with the scalar $\phi$ and 
  the metric \rf{ds-u}: $\phi\to\phi(u)+\delta\phi(t,u)$,  $\gamma\to\gamma(u)+\delta\gamma(t,u)$, 
  $\alpha\to\alpha(u)+\delta\alpha(t,u)$, $\beta\to\beta(u)+\delta\beta(t,u)$. The perturbed 
  equations (the scalar one and the Einstein equations $R\mN = - T\mN + \half \delta\mN T^\rho_\rho$), 
  in an arbitrary gauge and with an arbitrary radial coordinate $u$, have the form \cite{BR-Particles}
\bearr                                                     \label{e-phi1}
     2\e^{2\alpha-2\gamma} h \delta\ddot\phi - 2h[\df''
                     +\df' (\gamma'+2\beta'-\alpha')	+\phi'(\dg' + 2\db' -\da')]	
\nnn \inch
        - 2\delta h[\phi'' + \phi'(2\beta'+\gamma'-\alpha')]
			- h' \df' - \phi'\delta h' +  \delta(\e^{2\alpha}V_\phi) =0,
\yyy                                                       \label{01-1}           
    \delta\dot\beta' + \beta'\delta\dot\beta
        		- \beta' \delta\dot\alpha - \gamma' \delta\dot{\beta} = - h \phi'\delta\dot\phi,
\yyy        		                                     \label{00-1}
     \e^{2\alpha-2\gamma}(\delta\ddot\alpha+2\delta\ddot\beta)
           -\dg'' -\dg'(\gamma'+2\beta'-\alpha')-\gamma'(\dg' + 2\db' -\da')
                    = \delta(\e^{2\alpha} V),
\yyy        		                                     \label{11-1}
     \delta(\e^{2\alpha-2\beta}) + 2\e^{2\alpha-2\gamma}\delta\ddot\beta
          - 2(\beta'+\gamma')\db' - 2\beta'\dg'
                    = \delta(\e^{2\alpha}V - h\phi'^2),
\yyy                                                      \label{22-1}
    \delta(\e^{2\alpha-2\beta})  + \e^{2\alpha-2\gamma} \delta\ddot\beta
                    -\db'' -\db'(\gamma'+2\beta'-\alpha')-\beta'(\dg' + 2\db' -\da')  
                    = \delta(\e^{2\alpha} V).
\ear  
   Equations \rf{00-1} and \rf{22-1} are the $\binom{0}{0}$ and $\binom{2}{2}$ components of
   $R\mN = - T\mN + \half \delta\mN T^\rho_\rho$, while for the $\binom{1}{1}$ component 
   we have written, instead of $R^1_1$, the Einstein equation $G^1_1 = -T^1_1$, containing 
   only first-order derivatives in $u$; its static background form is \eq \rf{st-e}.
   In all these equations, quadratic terms $\propto\dot\phi{}^2$ are omitted, as well as
   the scalar field contribution to $R^0_0$, of the same order.
   Equation \rf{01-1} is easily integrated in $t$ giving
\beq          \label{01-1a}
		\delta\beta'+\delta\beta(\beta'-\gamma')-\beta'\delta\alpha=-h\phi'\delta\phi 
\eeq   
  (we are interested in time-dependent \pbs\ and do not add an arbitrary function of $u$). 
  
\begin{table}[t]
\centering
\caption{\small
	Types of trapped-ghost configurations and boundary-value problems (sub-problems) $\cP$
	into which the stability problem splits, see Sec.~\ref{sec:bvp}.
	Notations: $x_{\rm tr+} = \sq$ and $x_{\rm tr-}=- \sq$ are surfaces $\Strans$;  
	$x_{\rm hor}$ means a horizon; a throat is located at $x=0$. At $m=m_1$ and $m=m_3$ 
	the horizon coincides with	$\Strans$, at $m=m_2$ with the throat.}   \label{tab:classes}
\medskip	
\begin{tabular}{|c|l|l|c|}
\toprule
	range of $m$ & static region  &   special points & sub-problems \\
\midrule
$m<0$ & $x\in\R$, M-AdS \wh      &
			$x_{\rm tr-}$, throat, $x_{\rm tr+}$          
						& $\cP_{\rm AdS},\ \cP_{\rm mid},\ \cP_{\rm out}$\\
$m=0$ & $x\in\R$, symmetric M-M \wh   & 
			$x_{\rm tr-}$, throat, $x_{\rm tr+}$        
						& $\cP_{\rm left}\cong\cP_{\rm out},\ \cP_{\rm mid}$\\
$0<m<m_1$ & $x_{\rm hor} < -\sq$,  $x > x_{\rm hor}$   & 
						$x_{\rm tr-}$, throat, $x_{\rm tr+}$ 
											& $\cP_{\rm in-},\ \cP_{\rm mid},\ \cP_{\rm out}$\\
$m_1 \leq m <m_2$ & $-\sq \leq x_{\rm hor} < 0$, $x > x_{\rm hor}$    &
						throat, $x_{\rm tr+}$  	& $\cP_{\rm in},\ \cP_{\rm out}$\\
$m_2 \leq  m < m_3$ & $0 \leq x_{\rm hor} <\sq$, $x > x_{\rm hor}$     &
						 only $x_{\rm tr+}$ 			& $\cP_{\rm in},\ \cP_{\rm out}$\\
$m \geq m_3$ & $x_{\rm hor} \geq \sq$, $x > x_{\rm hor}$ &
						 no special points, $h>0$   & $\cP_{\rm all}$\\
\bottomrule
\end{tabular}
\end{table}

\subsection{Gauge invariants and the master equation}

  Perturbation gauges characterize reference frames in perturbed space-time, and transitions 
  between them (gauge transformations) preserving spherical symmetry
  can be described by small coordinate changes 
\beq                                                       \label{u,t trans}
    t \mapsto   t + \Delta t (t,u), \qquad u \mapsto  u + \Delta u (t,u),
\eeq
  with small $\Delta t$ and $\Delta u$. Then any scalar quantity over ($t, u$) subspace,
  such as, e.g., $\phi (t,u)$ and $r(t,u)$, acquires an increment:
\[
      \Delta\phi = \dot\phi \Delta t + \phi'\Delta u \approx \phi'\Delta u,\qq
      \Delta r = \dot r \Delta t + r'\Delta u \approx r'\Delta u,
\]
  and so on, in the linear approximation since $\dot\phi$, $\dot r$ and $\Delta t$ are small. 
  It is then easy to construct quantities whose increments due to the shifts (\ref{u,t trans})
  are zero, or {\it gauge-invariant quantities } \cite{BFZ11}, for example, 
\beq   
		\Psi\equiv\delta\beta-\frac{\beta'}{\phi'}\,\delta\phi,\qquad
		\Phi\equiv\delta\phi-\frac{\phi'}{\beta'}\,\delta\beta=-\frac{\phi'}{\beta'}\,\Psi.
					\label{invariants}
\eeq   
  (the prime denotes $d/du$ in the background static configuration).
  It is easy to notice that $\Phi$ coincides with $\delta\phi$ in the gauge $\delta\beta=0$ used 
  in \cite{BR-Particles}, while $\Psi$ coincides with $\delta\beta$ in the gauge $\delta\phi=0$. 
  
  In our family, with the coordinate $u =x$, we have $\phi'=1/(x^2+3)\ne 0$, hence $\Psi$ is 
  regular everywhere, whereas $\beta'=r'/r$ vanishes at the throat, hence $\Phi$ is singular there, 
  and therefore, the gauge $\delta\phi=0$ is preferable and will be used in further calculations.

  In the gauge $\delta\phi=0$, with $\delta\beta=\Psi$, perturbations of the scalar field 
  stress-energy tensor (\ref{SET}) arise only from the metric perturbations multiplied by the 
  background combinations $h\phi'^2=-r''/r$ and $V$. Thus the function $h(\phi)$
  and its derivatives enter only through the smooth quantity $r''/r$, and the next step is to 
  exclude extra metric variables $\da$ and $\dg$ to obtain a master equation for $\Psi$. 
  
  Let us proceed in terms of the metric (\ref{metric}) with the coordinate $u=x$, arbitrary $A(x)$, 
  $r(x)$, $h\phi'^2$ and $V$. Using the background equations (\ref{static}) and taking all \pbs\
  proportional to $e^{i\omega t}$, we obtain the following results.

  The $(tx)$ equation \rf{01-1a} gives
\beq   
		\delta\alpha=\Psi+\frac{r}{r'}\,\Psi'-\frac{rA'}{2Ar'}\,\Psi .         \label{dalpha}
\eeq   
  The $(xx)$ equation \rf{11-1} then gives
\beq   
		\delta\gamma'=\frac{r}{r'}\Big(\frac{r''}{r'}+\frac{A'}{2A}\Big)\Psi'
		+\Big[-\frac{\omega^2 r}{A^2r'}+\frac{r''}{r'}\Big(1-\frac{rA'}{2Ar'}\Big)+\frac{r'}{r}+\frac{A'}{2A}
		-\frac{1}{Arr'}-\frac{rA'^2}{2A^2r'}\Big]\Psi .      \label{dgamma}
\eeq   
  Substituting (\ref{dalpha}) and (\ref{dgamma}) (together with the derivative of the latter)
  into the $\binom{0}{0}$ equation \rf{00-1}, we obtain a closed second-order equation for $\Psi$.
  The same equation follows from the scalar field equation \rf{e-phi1}, in which
  $\delta\phi=\delta h=0$ in our gauge. The remaining equations, including the $(\theta\theta)$
  equation \rf{22-1} and the constraint $G^0_0 = -T^0_0$, are then satisfied identically,
  as they should by the Bianchi identities, as can be verified for the family \rf{r}, \rf{B} by 
  direct substitution.

  The resulting equation can be written in a self-adjoint form in terms of the tortoise coordinate
  $z$, defined by $d z=d x/A$:
\beq   
		\boxed{\;\frac{d}{d z}\Big(G\,\frac{d\Psi}{d z}\Big)+G\,\big[\omega^2-V_C(z)\big]\Psi=0,
		\qquad
		G=\frac{r^3r''}{r'^2}=-\frac{h\,r^4\phi'^2}{r'^2},\;}		\label{master}
\eeq   
  with the potential
\beq   
	V_C=\frac{A}{2r^2}\left[\,r^4B'\,\frac{r'r'''-2r''^2}{r'r''}+rr'A'-2Ar'^2-4\right],
		\qquad r^4B'=r^2A'-2Arr'=2(3m-x).                                  \label{VC}
\eeq   
  where the primes denote $d/d x$. Equation (\ref{master}) holds for any static solution of 
  (\ref{static}), with any $h(\phi)$ and $V(\phi)$. In particular, in the simplest case of the 
  Ellis wormhole solution ($A\equiv1$, $r^2=x^2+1$, $m=0$) one easily checks that 
  $V_C\equiv 0$. For $h\equiv-1$, Eq.\,(\ref{master}) is a pure scalar-field analog of the 
  CPS-type equation (36) of \cite{BIK-SV}: there we have $g^2=r^4\psi'^2/r'^2=r^3r''/r'^2=G$.
  Since $A = Br^2$ and $r^4B' = 2(3m-x)$, we have $rr'A'-2Ar'^2 = 2(3m-x)r'/r$,
  and \eq (\ref{VC}) simplifies to
\beq                                                   \label{VC-B}
		V_C = B(x)\bigg[(3m-x)\bigg(\frac{r'r'''-2r''^2}{r'r''}+\frac{r'}{r}\bigg)-2\bigg].
\eeq
  For the Ellis wormhole ($r^2=x^2+1$, $B=1/r^2$) the expression in parentheses 
  becomes equal to $-2/x$, whence $V_C\equiv0$ at once. For our family,
\bearr                             \label{V_C}
		V_C = \frac{2B(x)\big[8x^3(5-3x^2) - 3m\,(x^6-33x^4-45x^2-75)\big]}
				{x\,(x^2-15)(x^2+1)(x^2+5)},
\\ 		\lal
		G = -\frac{(x^2-15)(x^2+1)^3}{x^2(x^2+3)(x^2+5)^2}.                 \label{G}
\ear   
  with $B(x)$ given by \rf{B}.
  The function $G$ is positive in the ghost region $|x|<\sq$ and negative in the canonical regions.
  Note that at $m=0$ the numerator of \rf{V_C} is $O(x^3)$, so that $V_C$ is regular
  at the throat, whereas for $m\ne 0$ it has there a simple pole, see \eq (\ref{VC-throat}) below.

\begin{figure*}[t]
\centering
\includegraphics[width=0.9\textwidth]{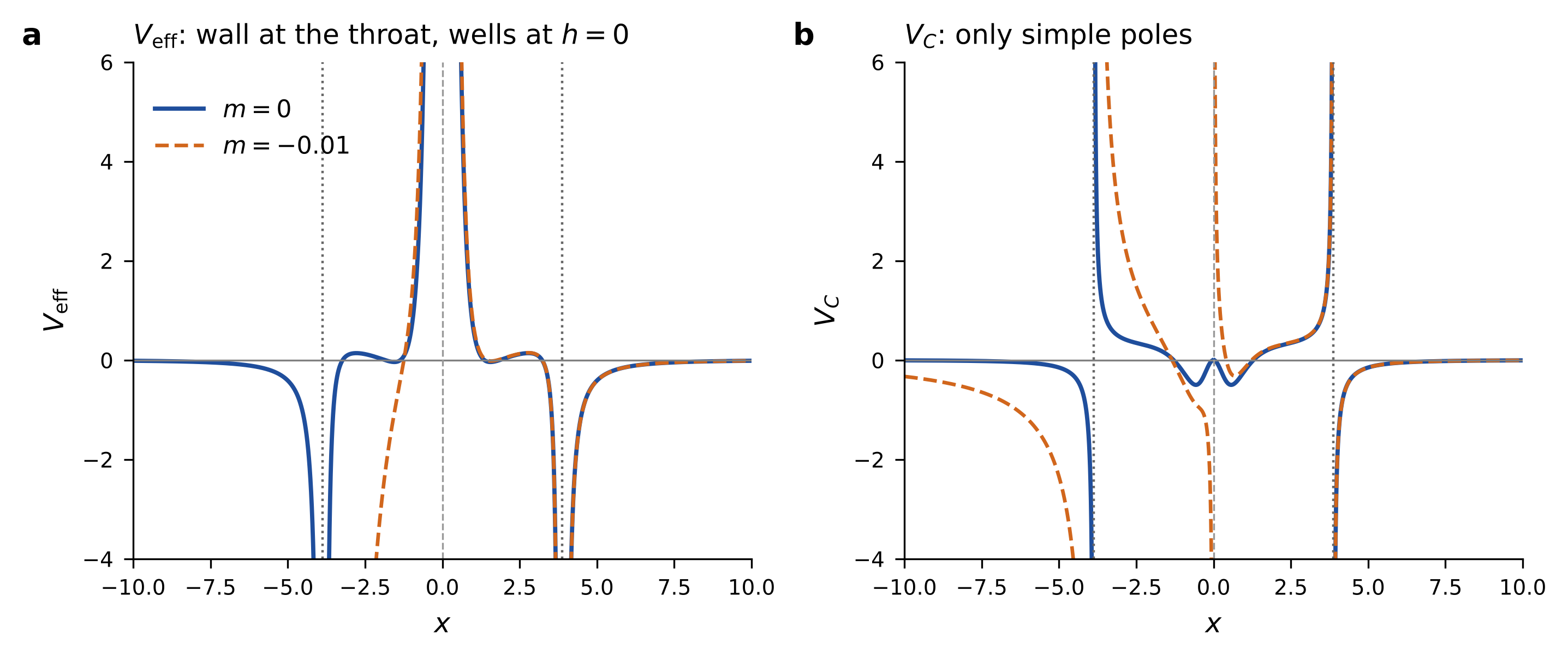}
\caption{\small
	  (a) The effective potential $\Veff$, \eq (\ref{Veff-rel}), and (b) the potential $V_C$ of 
	  the master equation (\ref{master}), \eq (\ref{V_C}), as functions of $x$ for the symmetric
	  wormhole ($m=0$, solid) and an asymmetric M-AdS wormhole ($m=-0.01$, dashed). 
	  Dotted lines show the transition surfaces $x=\pm\sq$, the dashed line shows the throat 
	  $x=0$. $\Veff$ has the wall $\approx 2/z^2$ at the throat and wells $\approx -1/[4(z-z_0)^2]$ 
	  at $x=\pm\sq$; $V_C$ has only simple poles at $x=\pm\sq$ and,
	  for $m=-0.01$, at $x=0$ (with residue $\simeq 0.278$, Eq.\,(\ref{VC-throat})). 
	  For $m=-0.01$, $\Veff$ tends to a negative constant ($\approx -9.4$) in the AdS region
	  $x\to-\infty$, where $A\propto x^2$ and $z$ tends to a finite value. }
\label{fig:pot}
\end{figure*}

\paragraph{Relation to the effective potential $\Veff$ and the gauge $\delta\beta=0$.}
  Away from zeros and poles of $G$, the substitution $\Psi=Y/\sqrt{|G|}$ brings
  (\ref{master}) to the Schr\"odinger-like form \rf{Schr} with
\beq   
		\Veff=V_C+\frac{(\sqrt{|G|})_{zz}}{\sqrt{|G|}}                  \label{Veff-rel}
\eeq   
  (the subscript $z$ means $d/dz$).
  By (\ref{invariants}), $Y=\mp\sqrt{|G|}\,\Psi=r\sqrt{|h|}\,\Phi$, which is exactly the variable
  $\psi=\delta\phi\,e^{\eta}$, $e^\eta=r\sqrt{|h|}$, used in Eq.\,(66) of \cite{BR-Particles}.
  Since the Schr\"odinger normal form in a given variable $z$ is unique, (\ref{Veff-rel}) coincides 
  with the effective potential (68) of \cite{BR-Particles} obtained there using the gauge 
  $\db =0$. Its two characteristic singularities are thus entirely contained in the weight 
  $\sqrt{|G|}$:
\begin{itemize}
\item 
	at a generic throat $G\propto z^{-2}$, so $(\sqrt{|G|})_{zz}/\sqrt{|G|}=2/z^2+\dots$,
	which is the wall (71) of \cite{BR-Particles};
\item 
	at a transition surface $h=0$ (say, at $z=z_0$) $G\propto(z-z_0)$, so that
	$(\sqrt{|G|})_{zz}/\sqrt{|G|}=-1/[4(z-z_0)^2]+\dots$, which is the well (82) of \cite{BR-Particles}.
\end{itemize}
  The potential $V_C$ itself is much milder. It has simple poles only, at $h=0$ (through the factor
  $1/r''$) and, for $m\ne0$ and $m\ne m_2$, at the throat (through $1/r'$);
  see Fig.\,\ref{fig:pot}.

\subsection{Perturbation behavior at the throat and at $\Strans$}

  Near $x=0$ we have $r'\simeq 5x/\sqrt{27}$, $G\approx1/(5x^2)$, and
\beq   
			V_C\approx\frac{117\pi}{2}\,\frac{m(m-m_2)}{x}+O(1).      \label{VC-throat}
\eeq   
  This pole vanishes for the symmetric wormhole ($m=0$) and when the throat coincides with 
  the horizon ($m=m_2$). In the variable $x$, the master equation (\ref{master}) reads
\beq                \label{master-0}
		\Psi''+(-2/x + p + \dots)\Psi' + (q/x + \dots)\Psi=0, 
\eeq		
  with the Frobenius indicial exponents $0$ and $3$.
  Here the dots denote regular terms, and the constants $p=p_0$ and $q=q_{-1}$ are the
  leading Laurent coefficients of $(GA)'/(GA)$ and $(\omega^2-V_C)/A^2$, respectively.
  Their values follow from (\ref{G}), (\ref{VC-throat}) and $A(0) = (52-117\pi m)/36$,
  $A'(0) = 18m$:
\beq                                                          \label{p0q-1}
		p = q = \frac{A'(0)}{A(0)} = \frac{648\,m}{52-117\pi m};
\eeq
  they do not depend on $\omega$ and vanish for $m=0$. Only $q$ enters in the first Frobenius
  step for the exponent-$0$ solution, $-2b_1 + q = 0$, whence $b_1 = q/2$, as in
  \eq (\ref{throat-sol}) below; higher coefficients and the resonance condition involve
  further Laurent coefficients. Equation \rf{master-0} truncated to 
  $\Psi''-(2/x)\Psi' +(q/x)\Psi=0$ is solved in Bessel functions as 
  $\Psi =x^{3/2} Z_3\big(2\sqrt{q x}\big)$, their small $x$ behavior is $C_1 + C_2 x^3, \
  C_i = \const$. More precisely, using Frobenius recursion, we obtain
  the general solution near the throat as
\beq
	\Psi=C_1\big(1+b_1x+b_2x^2+O(x^3)\big)+C_2\big(x^3+O(x^4)\big),
			\qquad b_1=\frac{324\,m}{52-117\pi m},                               \label{throat-sol}
\eeq
  where the $x^3$ term of the first solution is absorbed into $C_2$. Since the exponents
  differ by an integer, the second solution could in general contain a term $\propto\ln x$;
  however, the corresponding resonance condition at order $x^3$ is satisfied identically
  (for all $m$ and $\omega$), as verified by direct computation with the Laurent expansions
  of the coefficients. Hence both solutions are analytic. 
  Moreover, $b_1=A'(0)/[2A(0)]$, so the $1/x$ terms in
  \eq (\ref{dalpha}) for $\da$ cancel, and $\delta\alpha$ is finite at the throat. It has also been 
  verified that $\delta\gamma'$ is finite and continuous at $x=0$. Thus, as in \cite{BIK-SV}, 
  the throat is an apparent singularity of the master equation but no boundary condition is 
  needed there beyond smoothness, and solutions with $\Psi(0)\ne 0$ are precisely the 
  throat-radius (``breathing'') perturbations, $\delta r(t,0)=r_0 \Psi(t,0)$. In the $\delta\beta=0$
  language they correspond to the singular branch $Y\sim1/z$ that is discarded by the 
  naive condition $Y(0)=0$, and a Darboux transformation, with its requirement 
  of a nodeless seed function \cite{BIK-SV}, is therefore not needed. On the other hand, 
  such a ``breathing'' mode if revealed after a Darboux transformation leads to metric \pbs\ 
  smooth at the throat, as shown in a general form in \cite{BFZ11}.

  As to the transition surfaces $\Strans$ ($x_0=\pm\sq$), the weight $G$ has there a 
  simple zero, $(GA)'/(GA)=1/(x-x_0)+p_0+\dots$, 
  and $V_C$ has a simple pole. The indicial exponents are $0$ and $0$, so we can write
\beq   
		\Psi=C_1\,\Psi_{\rm reg}(x)+C_2\big[\Psi_{\rm reg}(x)\ln|x-x_0|+\dots\big],\qquad
		\Psi_{\rm reg}=1+b_1(x-x_0)+b_2(x-x_0)^2+\dots,                      \label{h0-sol}
\eeq   
  where $b_1=-q_{-1}$, $b_2=-(p_0b_1+q_{-1}b_1+q_0)/4$, and $q_{-1}$, $q_0$ are the 
  Laurent coefficients of $(\omega^2-V_C)/A^2$. By (\ref{dalpha}), a nonzero $C_2$ makes 
  $\Psi$, $\delta\alpha$ and $\Phi=-(\phi'/\beta')\Psi$ diverge at $x_0$. It is actually another 
  form of Eqs.\,(83), (84) of \cite{BR-Particles}, where $\delta\phi\sim C_1+C_2\ln|z|$. The 
  physical requirement of finite perturbations is $C_2=0$. Unlike the throat, a surface 
  $\Strans$ is a genuine singular point of the perturbation equation: the regular solution is 
  unique (up to a factor) and analytic through $x_0$. Consequently, regular solutions on 
  the two sides of $x_0$ are not independent, they constrain the same analytic function.

\subsection{Conditions at a horizon and spatial infinities}

  For $\omega^2=-\kappa^2<0$ (leading to an instability $\propto e^{\kappa t}$), 
  the boundary conditions are easily formulated for a horizon and flat infinity:
\begin{itemize}
\item 
	At a horizon, $z\to-\infty$: $\Psi\sim e^{\kappa z}\sim(x-x_{\rm hor})^{\kappa/A'(x_{\rm hor})}$, 
	a regular singular point with exponents $\pm\kappa/A'(x_{\rm hor})$.
\item 
	At flat infinity, $x\to\pm\infty$: $\Psi\sim e^{-\kappa|x|}$.
\end{itemize}	
	For the AdS end of an M-AdS wormhole ($m<0$), $x\to-\infty$, the choice is more subtle.
	In this limit, $z$ tends to a	finite value, and \eq\rf{master} reduces in the leading order to the 
	form $\Psi'' + 2\Psi'/x =0$, whence $\Psi\simeq c_1+c_2/x$. Both its independent solutions 
	are finite, and so is the relative perturbation $\delta r/r = \Psi$ of the spherical radius. 
	However, there is a reason to adopt the Dirichlet condition $c_1 = 0$. Indeed, consider the 
	invariant $\Psi$ according to \eq \rf{invariants} in the gauge $\db =0$, it then follows 
	$\Psi = -(\beta'/\phi')\df$;	furthermore, at AdS infinity $\beta' = r'/r \sim 1/x$ and 
	$\phi' \sim 1/x^2$ (see \rf{phi-h}), and we obtain $\df \sim \Psi/|x|$. Now let us estimate 
	the first-order increment of the total scalar field energy $\delta E$ due to $\df$: 
\[
		\delta E = \int \delta T^0_0 \sqrt{^3g} d^3 x, \qq 
		T^0_0 = h A \phi'{}^2 + V(\phi), 
\]	
	where $^3g$ is the 3D metric determinant, so that 
	$\sqrt{^3g}=A^{-1/2}r^2\sin\theta \sim |x|\sin \theta$ at AdS infinity. Next, an inspection
	shows that in the kinetic part of $\delta T^0_0$ the leading term is
	$2 hA\phi'\df' \sim c_1/x^2 + 2c_2/x^3$ since $\df \sim \Psi/|x|$. We see that the kinetic 
	part of $\delta E$ diverges if $c_1 \ne 0$ and is finite if $c_1 =0$. Therefore, we choose 
	the standard Dirichlet condition $\Psi \to 0 \then c_1 = 0$. As to the potential part of 
	$\delta E$, it diverges with any nonzero $c_1$ and/or $c_2$, but this looks natural due to 
	a nonzero background potential energy density $V(\phi)$ related to an effective 
	cosmological constant at the AdS asymptotic, and an increment $\df$ can shift this
	this density value.
	
	For a more general study of conditions at AdS infinity in field theories see 
	\cite{CPS20, Dapp18}. It should be noticed, however, that in \cite{CPS20} the Dirichlet 
	condition (80) for the Darboux-transformed master function $\chi$ is, in our notations,
	equivalent to $c_2 =0$. Thus an alternative choice of the boundary condition is possible.

\paragraph{The marginal case $\omega=0$:} decaying solutions then degenerate into 
   bounded ones. We use the continuous limit $\kappa\to 0$ of the above conditions, i.e., 
   $\Psi$ is bounded at a horizon (without a $\log(x-x_{\rm hor})$ term) and at flat infinity 
   (no term linear in $x$).

\subsection{Conditions for special mass values $m_1$, $m_2$, $m_3$.} 

   At these values of $m$ the horizon coincides with another special point, and conditions 
   at $x = x_{\rm hor}$ must be reconsidered.
   Let $\zeta = x-x_{\rm hor}$ and $\sigma=\kappa/A'_{\rm hor}$.
\begin{itemize}
\item
   At $m=m_1$ and $m=m_3$ the horizon coincides with $\Strans$, $x_{\rm hor}=\mp\sq$,
   and both $A$ and $G$ vanish there linearly. The pole of $V_C$ at $h=0$ is cancelled by
   the zero of $B = Ar^2$, so $V_C$ takes a finite value at $x_{\rm hor}$, to be obtained explicitly.
   Thus, let $A$ and $r''$ have simple zeros at 
   $x_{\rm hor}$, with $r'(x_{\rm hor})\ne 0$. In (\ref{VC}), all terms in the square brackets except 
   the first one vanish due to the factor $A$. In the first term,
   at $r''\to 0$, we have $(r'r'''-2r''^2)/(r'r'')\approx r'''/r''$, and $A/r''\to A'/r'''$
   by l'H\^opital's rule, whence $V_C(x_{\rm hor}) = \frac{1}{2} r^2B'A'\big|_{x_{\rm hor}}$.
   Finally, since $A'_{\rm hor}\approx r^2B'\big|_{x_{\rm hor}}$, we obtain
\beq                                                             \label{VC-hor-tr}
	V_C(x_{\rm hor}) = \tfrac12 A'^2_{\rm hor}
\eeq
   for any $h(\phi)$ and $V(\phi)$ as long as a simple horizon coincides with a transition
   surface. Hence $P=2/\zeta+O(1)$,
   $Q=-(\sigma^2+1/2)/\zeta^2+O(1/\zeta)$, and the indicial exponents are
\beq                                                             \label{s-tr-hor}
	s_\pm = \tfrac12\Big[-1\pm\sqrt{3+4\sigma^2}\Big].
\eeq
   Since $s_- < -1$, this branch diverges at the horizon, while $s_+>0$ for all $\kappa\geq 0$.
   Finiteness of perturbations thus selects the solution $\Psi\propto\zeta^{s_+}$,
   vanishing at the horizon. Thus the regularity condition at $\Strans$ merges with the horizon 
   condition, but this transition surface no longer separates the static region into sub-ranges.
\item
   At $m=m_2$ the horizon is located at the throat $x=0$ (a ``black throat''), where
   $A\approx A'(0)\,x$ with $A'(0)=18m_2=8/\pi$, and $G\approx 1/(5x^2)$. The pole of 
   $V_C$ at the throat vanishes by (\ref{VC-throat}). Its value at $x=0$ is again found in a 
   general form: let $A$ and $r'$ have simple zeros at $x_{\rm hor}$, with $r''(x_{\rm hor})\ne 0$.
   In (\ref{VC}), the terms the only nonvanishing term is 
   $A\cdot(-2r^4B'\,r''/r') \to -2r^4B'A'$, since $A/r'\to A'/r''$.
   Using again $A'_{\rm hor}=r^2B'\big|_{x_{\rm hor}}$, we obtain
\beq                                                             \label{VC-hor-thr}
	V_C(x_{\rm hor}) = -r^2B'A'\big|_{x_{\rm hor}} = -A'^2_{\rm hor}
\eeq
   for any simple black throat. Hence $P=-1/x+O(1)$, $Q=(1-\sigma^2)/x^2+O(1/x)$, and the 
   exponents are $s_\pm = 1\pm\sigma$, that is, $\Psi\propto x\,e^{\pm\kappa z}$ since 
   $z\approx \ln x/A'(0)$. We select $s_+$, which
   continues the condition $\Psi\sim e^{\kappa z}$ used at a generic horizon; in terms of the
   Kruskal-like null coordinates $U, V$, the perturbation $e^{\kappa t}\Psi$ with $s=s_+$ is
   proportional to $(-U)V^{1+2\sigma}$ and is smooth at the future horizon $U=0$, whereas the
   $s_-$ branch behaves as $(-U)^{1-2\sigma}V$. For $\kappa=0$ the exponents coincide, $s=1$,
   and the condition is the absence of a term $\sim x\ln x$. In all cases $\Psi(0)=0$, so that the
   radius of a black throat is not perturbed.
\end{itemize}

\section{Boundary-value problems and the criterion for a global mode}\label{sec:bvp}

  The transition surfaces $\Strans$ divide the static region into sub-ranges. In each of them,
  Eq.~(\ref{master}) with the conditions of Sec.~\ref{sec:pert} poses a boundary-value problem. 
  We use the following notations (cf. Table~\ref{tab:classes}):
\begin{itemize}
\item 
	$\cP_{\rm out}$: $x\in(\sq,\infty)$, $\Psi$ regular at $\sq$ and decaying as $x\to +\infty$;
\item 
	$\cP_{\rm mid}$: $x\in(-\sq,\sq)$, $\Psi$ regular at both ends; the throat lies inside
	and requires only smoothness.
\item 
	$\cP_{\rm left}$ (for $m=0$): $x\in(-\infty,-\sq)$, $\Psi$ regular at $-\sq$ and decaying
	as $x\to -\infty$.
\item
	$\cP_{\rm AdS}$ (for $m<0$): $x\in(-\infty,-\sq)$, $\Psi$ regular at $-\sq$, and 
	$\Psi\to 0$ as $x \to -\infty$.
\item 
	$\cP_{\rm in}$: $x\in(x_{\rm hor},\sq)$, for a horizon region in a black universe 
	with $m_1\leq m<m_3$; 	it contains the throat if $m<m_2$; at $m=m_1$ it starts at a horizon
	coinciding with $\Strans$, and at $m=m_2$ at a black throat, with the conditions
	described in Sec.\,\ref{sec:pert}.
\item 
	$\cP_{\rm in-}$: $x\in(x_{\rm hor},-\sq)$, for a horizon region at deep negative $x$ if 
	$0 < m < m_1$.
\item 
	$\cP_{\rm all}$: $x\in(x_{\rm hor},\infty)$, for $m\geq m_3$; at $m=m_3$ the horizon
	coincides with $\Strans$.
\end{itemize}
  In each sub-range the weight function $G$ has a fixed sign. Only $\cP_{\rm mid}$ and
  $\cP_{\rm in}$ (for $m<m_2$) contain a throat, where $G\to+\infty$; in these problems
  the natural norm $\int|G|\Psi^2d z$ diverges for breathing modes, as in the even sector 
  discussed in \cite{BIK-SV}. Complex eigenvalues are therefore not excluded a priori, 
  and we seek them explicitly in Sec.\,\ref{sec:num}.

\paragraph{Criterion:} A physically admissible perturbation must be finite everywhere, so 
  $C_2=0$ in \eq \rf{h0-sol} at each transition surface. It must also be continuous, since 
  $\delta\beta$ and $\delta\phi$ are continuous and so is $\Psi$. As shown above, the 
  regular solution at $x = x_0$ is unique and analytic. On the other hand, it cannot vanish 
  identically on one side of $x_0$ without vanishing at $x_0$ itself, while 
  $\Psi_{\rm reg}(x_0)\ne0$. Hence a global mode with given $\omega^2$ exists if and only 
  if $\omega^2$ is an eigenvalue of every sub-problem of the configuration. With two or three
  sub-problems, a common eigenvalue requires one or two coincidences. For a one-parameter 
  family it can therefore occur at most at special values of the parameter. This is the precise 
  form of the stabilizing role of transition surfaces anticipated in \cite{BR-Particles}. 
  Meanwhile, configurations with $m\geq m_3$ do not contain $\Strans$ in the static region,
  and for them any eigenvalue refers to a global mode.

  It is worth noting what happens to the dynamics near $\Strans$. In the time domain,
  \eq (\ref{master}) reads $\Psi_{tt}=\Psi_{zz}+(G_z/G)\Psi_z-V_C\Psi$, and near $z_0$ 
  the first-order coefficient behaves as $1/(z-z_0)$. It is the structure of the radial Laplacian 
  in two dimensions near the origin. Regular solutions on each side are then determined by 
  data on that side alone, while continuity of $\Psi$ at $z_0$ is an extra condition. The 
  above criterion expresses this in the frequency domain. Whether general initial data can 
  be evolved consistently across $z_0$ within linear theory is an open question that deserves 
  a separate study.

\bigskip

\section{Numerical method}\label{sec:num}

  We are looking for growing perturbations, $\sim e^{\kappa t}$ with $\kappa > 0$,
  $\omega^2 = -\kappa^2$ (note that $\kappa=0$ corresponds to linearly growing \pbs). 
  Our computations will use the coordinate $x$ since all necessary quantities are known 
  as functions of $x$. With $d/dz = A\,d/dx$, the master
  equation (\ref{master}) is rewritten in terms of $x$ as
\beq                                                              \label{master-x}
	\Psi'' + P(x)\,\Psi' + Q(x)\,\Psi = 0, \qquad
	P = \frac{(GA)'}{GA}, \qquad
	Q = \frac{\omega^2 - V_C}{A^2} = -\frac{\kappa^2 + V_C}{A^2},
\eeq
  where, as before, the prime denotes $d/dx$. We apply the shooting method: fixing 
  the parameter $\kappa$, we start integration at one end $x=x_1$ of a particular range of 
  $x$ with initial data corresponding to the physically preferable solution to \eq \rf{master-x} 
  among the two independent ones; at the other end, $x=x_2$, integration leads to a 
  linear combination of solutions $C_a\Psi_a + C_b\Psi_b$, where, say, $\Psi_a$ is 
  admissible (``good'') while $\Psi_b$ is ``bad'' according to the boundary condition at 
  $x=x_2$. Our task is to find such values of $\kappa$ that $C_b=0$.   
  For convenience, we define the ``shooting function'' $F(\kappa)$ as the value of $C_b$
  obtained at given $\kappa$ in a particular sub-problem, therefore, zeros (or roots) of 
  $F(\kappa)$ are the sought-for eigenvalues.
  
  In our sub-problems, both $x_1$ and $x_2$ in the relevant ranges of $x$ are singular 
  points of \eq\rf{master-x} or infinities. Therefore, at starting points we have
  to begin numerical integration at regular points close to $x_1$ with initial data 
  obtained from asymptotic expressions for good solutions near such $x_1$.  
  At ending points, we have to define $F(\kappa)$ close to $x_2$ in different ways, each time 
  as a combination of $\Psi$ and $\Psi'$ that only vanishes for a good solution. 
  
  Our {\bf starting points} are either transition surfaces or horizons.
  If it is $\Strans$, $x_1= x_0=\pm \sq$, then in its close neighborhood 
  we have $P = 1/\xi + p_0 + O(\xi)$ and $Q = q_{-1}/\xi + q_0 + O(\xi)$, where $\xi = x - x_0$.  
  The good solution is by (\ref{h0-sol})
\beq                                                          \label{num-reg}
	\Psi_{\rm reg} = 1 + b_1\xi + b_2\xi^2 + O(\xi^3),\qquad
	b_1 = -q_{-1}, \qquad b_2 = -\tfrac14(p_0 b_1 + q_{-1}b_1 + q_0).
\eeq
  In practice, integration starts at $|\xi| = 10^{-3}$, and the Laurent coefficients of $P$ 
  and $Q$ are calculated numerically with appropriate accuracy.
  
  If the starting point is a horizon, $x_1 = x_{\rm hor}$, we have near it 
  $A(x) \approx A'_{\rm hor}\zeta$, where $\zeta =x-x_1$ and 
  $A'_{\rm hor}=A'\big|_{x=x_1}>0$ since horizons are simple in our model. 
  In \eq \rf{master-x} we obtain $P = 1/\zeta + p_0 + O(\zeta)$ 
  (since $A'/A \approx 1/\zeta$ and $G'/G$ is finite) and
  $Q = -s^2/\zeta^2 + q_{-1}/\zeta + O(1)$, where the leading term comes from
  $-\kappa^2/A^2$, and $s = \kappa/A'_{\rm hor}$. Then the good solution has the form  
\beq                                                              \label{num-hor}
	\Psi = \zeta^s(1 + c_1\zeta), \qquad c_1 = -\frac{p_0 s + q_{-1}}{2s+1}.
\eeq
  Integration starts at $\zeta = 10^{-5}$ with the values of $\Psi$ and $\Psi'$ given by
  (\ref{num-hor}); the neglected terms are of relative order $\zeta^2 = 10^{-10}$.
  At the special masses $m_1$, $m_2$, $m_3$, the initial data are $\Psi=\zeta^{s_+}$,
  $\Psi'=s_+\zeta^{s_+-1}$ at $\zeta=10^{-5}$, with $s_+$ given in Sec.\,\ref{sec:pert};
  the neglected terms are then of relative order $\zeta$. Near (but not at) $m_2$ the
  horizon is very close to the throat, and the starting point must satisfy
  $\zeta\ll |x_{\rm hor}|$.
  
  The {\bf end points} $x = x_2$ can be $\Strans$, a flat infinity or an AdS infinity.
  If it is $\Strans$, $x_2= x_0=\pm \sq$, then near it, at $x = x_0+\xi$, the solution has the form
  $\Psi = C_1\Psi_{\rm reg} + C_2\Psi_{\log}$, where $\Psi_{\log} =\Psi_{\rm reg}\ln|\xi|+O(\xi)$ 
  is the second solution in (\ref{h0-sol}), and we need $F(\kappa) = C_2$. Estimation of 
  $\Psi_{\rm reg}$ and $\Psi'$ at small $\xi$ shows that we can take for $F(\kappa)$ their
  Wronskian:
\beq                                                              \label{num-Ftr}
	F = \xi\,\big(\Psi\,\Psi_{\rm reg}' - \Psi'\,\Psi_{\rm reg}\big) = -C_2\,\big[1 + O(\xi)\big].
\eeq
  In practice, since $\Psi_{\rm reg}$ is known with a relative error $O(|\xi|^3)$, the 
  contribution of the good part $C_1\Psi_{\rm reg}$ to $F$ is suppressed up to 
  $\sim 10^{-9}C_1$ for $|\xi| = 10^{-3}$.
 
  At flat infinity, $x_2 = +\infty$, it appears reasonable to define 
\beq                      \label{F-inf}
  		F(\kappa) =(\kappa\Psi+\Psi')e^{-\kappa x}, \qq
  		x=X=\max (80,30/\kappa)\ ({\rm up\ to\ 4000}),
\eeq  		
  which is continuous at $\kappa=0$; this definition enables keeping the numbers dealt with 
  of order unity.  At left flat infinity ($m=0$, $x_2 = -\infty$) everything is the same with 
  $x$ replaced by $|x| = -x$, i.e., $F(\kappa) = (\kappa\Psi - \Psi')\,e^{-\kappa|X|}$. 
  Due to symmetry of the solution with $m=0$, this sub-problem $\cP_{\rm left}$ is 
  equivalent to $\cP_{\rm out}$.
  
  At left AdS infinity ($m<0$, $x \to -\infty$), we have $B(x) \to-39\pi m/2 > 0$,
  $G\to -1$, $P\approx 2/x$, while $V_C\to 0$ and $Q = O(x^{-4})$.
  Thus \eq (\ref{master-x}) reduces to $\Psi'' + (2/x)\Psi' = 0$, whence
  $\Psi \approx c_1 + c_2/x$, and both solutions are bounded. As stated in Sec.\,\ref{sec:pert},
  we adopt the Dirichlet condition $c_1 = 0$. Since $\Psi \approx c_2/x$, we can write 
  $c_1 = \Psi + x\Psi'$, and the shooting function is 
\beq  
  	F(\kappa) = \Psi + X\Psi',              \label{Psi-AdS}
\eeq  	
  to be evaluated, e.g., at $X =-2 \times 10^4$ , with an error of order $10^{-9}$.
  
  Furthermore, the sub-problems $\cP_{\rm mid}$ and $\cP_{\rm in}$ (for $m<m_2$) 
  contain the throat $x=0$. As shown in Sec.\,\ref{sec:pert}, both local solutions are analytic 
  there, and the solution smoothly continues. However, the coefficients of
  (\ref{master-x}) are singular at $x=0$, since $P \approx -2/x$ and, for $m\ne0$,
  $Q \approx q_{-1}/x$, and to avoid losing numerical accuracy at integration near this 
  point, we use analyticity and pass $x=0$ along a half-circle $x=\rho e^{i\theta}$ 
  in the complex $x$ plane, with $\rho=\min(0.3,|x_{\rm hor}|/2)$. Since both local 
  solutions are analytic, the results must not depend on whether the upper or lower 
  half-circle is used, and this has been verified up to $10^{-12}$.
  
  The arrangements of all sub-problems have been summarized in Table\,\ref{tab2}. 
\begin{table}[th]
\centering
\caption{\small
	The shooting procedure for all sub-problems of Sec.\,4. \label{tab2}}
\medskip
\begin{tabular}{|l|l|c|l|}
\toprule
	Sub-problem & Start: initial data & Throat & End: shooting function $F(\kappa)$ \\
\midrule
$\cP_{\rm out}$  & $x=\sq$: series (\ref{num-reg}) & --- & $x\to+\infty$: Eq.\,(\ref{F-inf})\\
$\cP_{\rm mid}$  & $x=-\sq$: series (\ref{num-reg}) & yes 
		& $x=\sq$: Wronskian (\ref{num-Ftr}) \\
$\cP_{\rm left}$ ($m=0$) & $x=-\sq$: series (\ref{num-reg}) & --- 
		& $x\to-\infty$: Eq.\,(\ref{F-inf}) with $x\to|x|$\\
$\cP_{\rm AdS}$ ($m<0$) & $x=-\sq$: series (\ref{num-reg}) & ---
		& $x\to-\infty$: \eq \rf{Psi-AdS}\\
$\cP_{\rm in-}$ ($0<m<m_1$)  & $x_{\rm hor}$: Eq.\,(\ref{num-hor}) & --- 
		& $x=-\sq$: Wronskian (\ref{num-Ftr}) \\
$\cP_{\rm in}$ ($m_1\leq m<m_3$) &$x_{\rm hor}$: Eq.\,(\ref{num-hor}) &
		 if $m<m_2$ & $x=\sq$: Wronskian (\ref{num-Ftr}) \\
$\cP_{\rm all}$ ($m\geq m_3$) &$x_{\rm hor}$: Eq.\,(\ref{num-hor}) & --- 
		& $x\to+\infty$: Eq.\,(\ref{F-inf})\\
\bottomrule
\end{tabular}
\end{table}

  Integration has been carried out using an eighth-order Runge--Kutta (DOP853) scheme 
  with relative tolerance $10^{-11}$. The coefficients of (\ref{master-x}) are evaluated from 
  the explicit forms (\ref{r}),  (\ref{B}), (\ref{VC}) and (\ref{G}). Real roots are located by sign 
  changes of $F$ on a grid ($0\le\kappa\le1.6$, extended to $\kappa\le 6$ in the middle and
  inner problems and to $\kappa\le 4$ for $\cP_{\rm out}$ at $m=0$) and refined by Brent's 
  method guaranteeing convergence of the procedure.
  Complex roots in the half-plane $\re\,\kappa>0$, which may arise due to loss of self-adjointness
  in the presence of a throat, were searched for with the argument principle on the rectangle
  $0.03\leq\mathrm{Re}\,\kappa\leq 3.2$, $0.02\leq\mathrm{Im}\,\kappa\le1.5$ for
  $\cP_{\rm mid}$ ($m=0,-0.02,-0.1$) and $\cP_{\rm in}$ ($m=0.02,0.0995,0.13,0.3$).
  By the argument principle, the number of zeros of $F(\kappa)$ inside a closed contour 
  $C$ in the complex plane of $\kappa$ is equal to the number of times the curve 
  $F(\kappa),\ \kappa \in C$, winds around the origin. In our cases the winding number was 
  always zero. It was found that changing the offsets from singular points and the
  radius $\rho$ changed the obtained eigenvalues by less than $10^{-9}$.

\section{Results}\label{sec:results}

  Let us recall that all quantities are evaluated in units of the length scale $a$ of (\ref{r}); 
  in particular, the throat radius is $r_0=a/\sqrt3$.

\subsection{The symmetric wormhole, $m=0$}

  The symmetric M-M wormhole involves three sub-problems: $\cP_{\rm left}$ and
  $\cP_{\rm out}$, which are mirror images of each other, and $\cP_{\rm mid}$. We find:
\begin{itemize}
\item 
	$\cP_{\rm out}$ (and $\cP_{\rm left}$): there is a single growing mode with
	$\kappa_{\rm out}=0.2086110$; no others with $\kappa \le 4$;
\item 
	$\cP_{\rm mid}$: there are two growing modes, $\kappa_{\rm mid}^{(1)}=0.6155436$ 
	and $\kappa_{\rm mid}^{(2)}=2.5637810$. Both are even in $x$, with $\Psi(0)\ne0$,
	 i.e., these are throat-radius modes. The odd sector, which coincides with the naive
	 $\delta\beta=0$ problem assuming $Y(0)=0$, contains no growing modes. 
	 There are no complex eigenvalues.
\end{itemize}
  The breathing unstable mode of the ghost region thus exists when the ghost is 
  trapped. Its dimensionless rate $\kappa_{\rm mid}^{(1)}r_0 \simeq 0.355$ is smaller than 
  the Ellis value $\kappa a=1.18197$ \cite{GGS09a,CPS20,BIK-SV} by a factor of $\sim 3$. 
  Most importantly, the spectra of $\cP_{\rm mid}$ and $\cP_{\rm out}$ have no common 
  points. Thus there is no global growing mode, and the symmetric trapped-ghost wormhole 
  is linearly stable under spherical perturbations. Each sub-problem taken alone shows
  instability, including the outer problem with its canonical scalar. The stability is entirely 
  due to the regularity condition at the transition surfaces.
  
\begin{figure*}[t]
\centering
\includegraphics[width=0.75\textwidth]{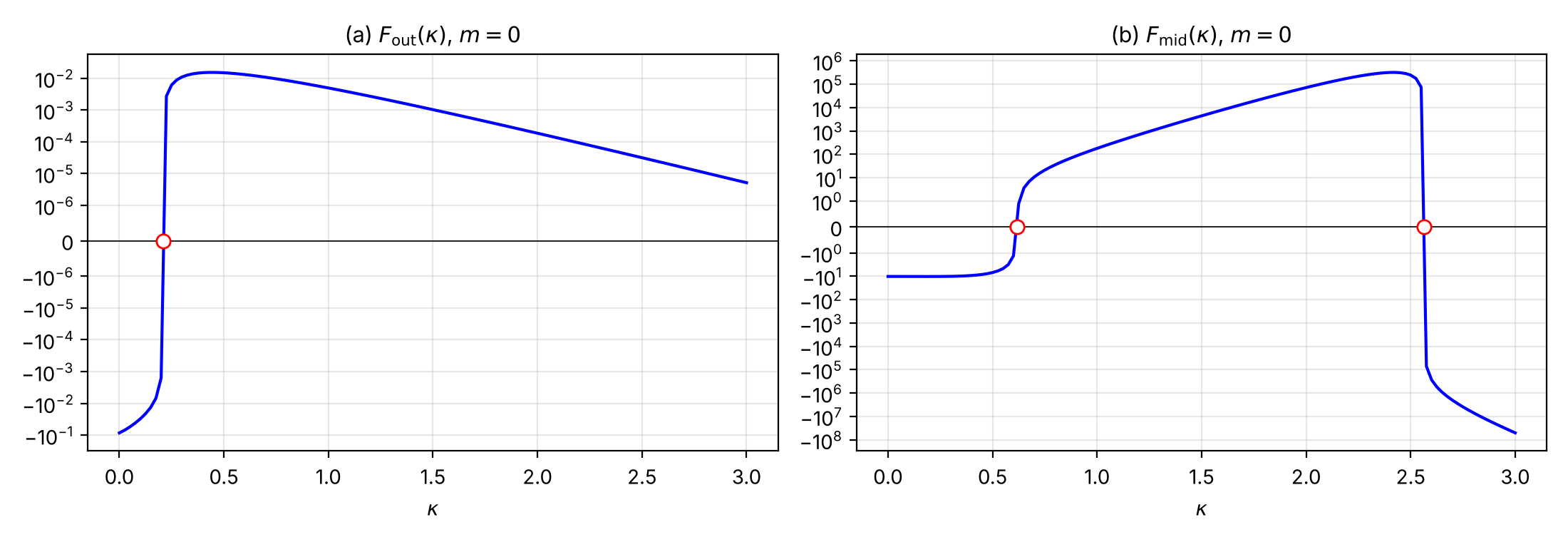}
\caption{\small
  The shooting functions $F(\kappa)$ for the symmetric wormhole, $m=0$: 
  (a) $F_{\rm out}(\kappa)$, Eq.\,(\ref{F-inf}), and (b) $F_{\rm mid}(\kappa)$, Eq.\,(\ref{num-Ftr}),
  both normalized by $\Psi_{\rm reg}=1$ at the starting transition surface. The vertical axes 
  use a scale linear near zero and logarithmic for large $|F|$. Circles mark zeros of $F$, i.e., 
  the eigenvalues $\kappa_{\rm out}=0.2086$ and $\kappa_{\rm mid}^{(1,2)}=0.6155,\ 2.5638$. 
  The rapid decrease of $F_{\rm out}$ at large $\kappa$ is due to the factor $e^{-\kappa X}$ 
  and does not affect the zeros.}
\label{fig:shoot}
\end{figure*}

  Figure \ref{fig:shoot} illustrates the process of solving the eigenvalue problem for $m=0$.

\subsection{Asymmetric wormholes, $m<0$}

  At $m<0$ the left end is AdS. Table\,\ref{tab:wh} lists the eigenvalues for $-0.125\lesssim m\le 0$; 
  the example $m=-0.02$ (see Fig.~\ref{fig:bg}) is a typical asymmetric wormhole with 
  $|m|$ small enough for the AdS curvature to be weak, $B(-\infty)=1.225$. The outer branch 
  changes very little, $\kappa_{\rm out}\simeq 0.209$--$0.216$. The first middle-region mode 
  grows from $0.616$ to a maximum of about $0.747$ at $m\approx-0.05$ and then decreases. 
  In the AdS region $\cP_{\rm AdS}$ with the Dirichlet condition $c_1=0$ there are no growing
  modes at all: none for $\kappa<1.4$ at all $m$ studied, and none for $\kappa<4$ at $m=-0.02$.    
  In any case, no common eigenvalue of all three sub-problems have been found for
  any $m > -1$. One can only notice the emergence of coinciding eigenvalues of  $\cP_{\rm mid}$ 
  and $\cP_{\rm out}$ at $m =m_{**} = -0.121564$, but the absence of 
  such a mode in $\cP_{\rm AdS}$ prevents the existence of a global mode of \pbs.
  Asymmetric trapped-ghost wormholes with such $m$ are thus stable 
  in the same sense as the symmetric one. 
\begin{table}[t]
\centering
\caption{\small
	Growing-mode rates $\kappa$ ($\omega^2=-\kappa^2$) of the sub-problems
	for asymmetric wormholes, $m\leq 0$. The AdS region ($m<0$) does not produce growing
	modes. There is a common eigenvalue of $\cP_{\rm mid}$ and $\cP_{\rm out}$
	at $m_{**} -0.121564$; at $m<m_{00}=-0.125521$ mode 1 is absent.}
\label{tab:wh}\medskip
\begin{tabular}{rccc}
\toprule
$m$ & $\cP_{\rm out}$ & $\cP_{\rm mid}$, mode 1 & $\cP_{\rm mid}$, mode 2 \\
\midrule
$0$ & 0.208611 & 0.615544 & 2.563781 \\
$-0.005$ & 0.209000 & 0.643227 & 2.632358 \\
$-0.01$ & 0.209389 & 0.666949 & 2.699286 \\
$-0.02$ & 0.210169 & 0.704855 & 2.826392 \\
$-0.05$ & 0.212511 & 0.746868 & 3.178666 \\
$-0.1$ & 0.216430 & 0.532195 & 3.775709 \\
$-0.12$ & 0.218003 & 0.257117 & 4.031312 \\
$m_{**}$ & 0.218126 & 0.218126 & 4.051721 \\
\bottomrule
\end{tabular}
\end{table}
\subsection{Black universes, $m>0$}\label{sec:bu}
\begin{figure*}[t]
\centering
\includegraphics[width=0.75\textwidth]{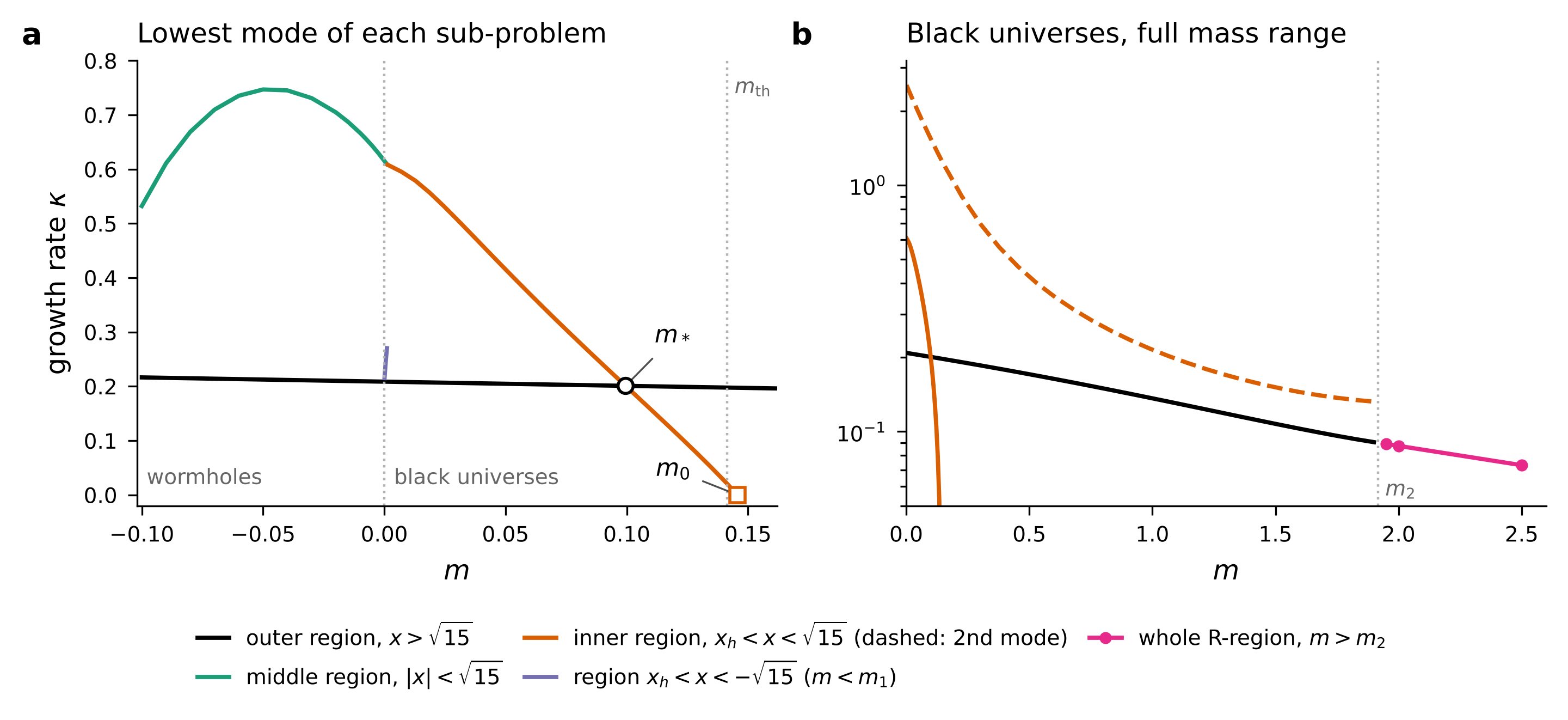}
\caption{\small
	Growth rates $\kappa$ of the sub-problems as functions of $m$. (a) Lowest modes 
	for wormholes ($m\leq 0$) and black universes with small $m$. The inner 
	(horizon-to-$\Strans$) branch crosses the outer branch at $m_*$ (circle), with the 
	only common eigenvalue, and reaches $\kappa=0$ at $m_0$ (square). The short 
	segment near $m=0^+$ is the branch of $\cP_{\rm in-}$ that exists at $m<m_1$. 
	(b) The full mass range of black universes, with a logarithmic scale of $\kappa$: 
	the second inner mode (dashed) remains above the outer branch up to $m_3$. 
	At $m>m_3$ the single remaining problem has a growing mode, shown in magenta.}
\label{fig:spec}
\end{figure*}
\begin{figure*}[t]
\centering
\includegraphics[width=0.75\textwidth]{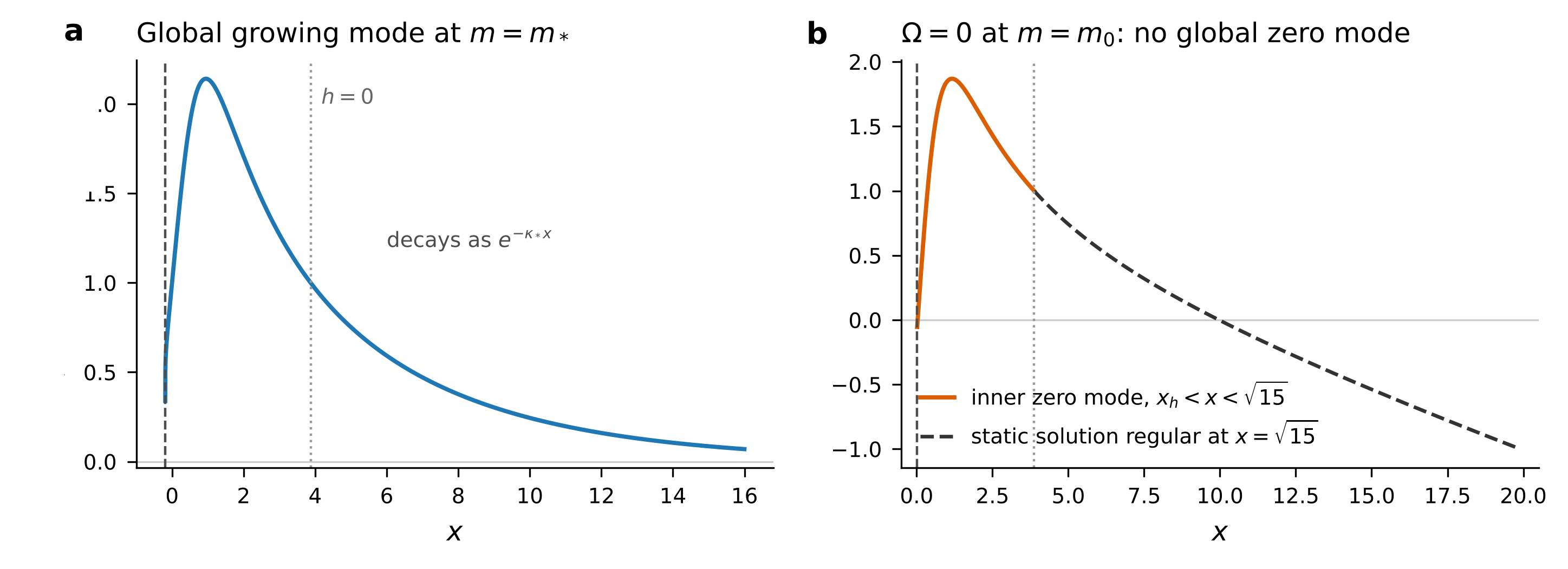}
\caption{\small
	(a) The global growing mode of $\Psi$ at $m_*=0.09951$, $\kappa_*=0.20091$, normalized
	 by $\Psi(\sq)=1$. Dashed line: the horizon; dotted line: $\Strans$. The minimum of 
	 $r$ at $x=0$ is a throat, and $\Psi(0)\ne 0$. (b) At $m_0=0.14570$: the zero mode 
	 of the inner problem (solid) and the unique static solution regular at $x=\sq$ on 
	 the outer side (dashed), which grows linearly at large $x$. 
	 Hence there is no global static mode.}
\label{fig:modes}
\end{figure*}

  The results are collected in Table \ref{tab:bu} and Fig.\,\ref{fig:spec}.

\paragraph{Mass range $0<m<m_1$.} The horizon lies beyond the left transition surface, 
   and there are three sub-problems $\cP_{\rm in-}, \cP_{\rm mid}, \cP_{\rm out}$. The 
   middle and outer branches continue smoothly from $m=0$
   ($\kappa_{\rm mid}^{(1)}\simeq 0.61$, $\kappa_{\rm out}\simeq 0.2085$). The problem
   $\cP_{\rm in-}$ yields one mode, $\kappa_{\rm in-}=0.2216$ at $m=2\times10^{-4}$, 
   which increases to $0.270$ at $m=0.0011$ and decreases towards $\kappa_{\rm out}$ 
   in the limit $m\to0^+$, when the left part of space-time becomes asymptotically flat. 
   No common eigenvalue arises.

\paragraph{Mass range $m_1<m<m_3$.} Due to the horizon's position, only two
  sub-problems are left, $\cP_{\rm in}$ and $\cP_{\rm out}$. The two modes of
  $\cP_{\rm in}$ continue the two middle-region modes: at $m=0.0013$,
  $\kappa_{\rm in}^{(1)}=0.60841$ and $\kappa_{\rm in}^{(2)}=2.54595$, to be compared 
  with $\kappa_{\rm mid}=0.60933$ and $2.54869$ at $m=0.0011$. As $m$ grows, the 
  horizon approaches the throat, and the lower branch descends almost linearly. It crosses 
  the outer branch at 
\beq   
		m_*=0.0995118,\qquad
		 \kappa_*=\kappa_{\rm in}^{(1)}(m_*)=\kappa_{\rm out}(m_*)=0.2009079
		 \quad(\omega_*^2=-0.040364),                                   \label{mstar}
\eeq   
  where the horizon is at $x_{\rm hor}=-0.18961$, and the throat is still in the static region. 
  At this mass the two sub-problems share an eigenvalue, and there is a global exponentially
  growing mode. Its eigenfunction, shown in Fig.\,\ref{fig:modes}(a), decays at the horizon, 
  passes smoothly through the throat with $\Psi(0)\ne 0$ (a breathing mode) and through 
  the transition surface, and decays at infinity. The coefficient of the logarithmic solution 
  at $x=\sq$ is below $2\times10^{-10}$ at the normalization $\Psi(\sq)=1$. At any other 
  $m$ in this range the eigenvalues do not coincide. The upper branch $\kappa_{\rm in}^{(2)}$
  decreases monotonically from $2.546$ to $0.132$ at $m=1.9$, and it remains above 
  $\kappa_{\rm out}$ throughout ($0.0906$ at $m=1.9$).

\paragraph{The eigenvalue $\omega=0$.} The lower inner branch does not stop at $m_*$: 
  it reaches $\kappa=0$ at
\beq   
		m_0=0.1456967,\qquad x_{\rm hor}(m_0)=0.016778,                      \label{m0}
\eeq   
  that is, when the minimum of $r$ is slightly beyond the horizon ($m_2<m_0$). Near $m_0$ 
  the branch is almost linear, $\kappa_{\rm in}^{(1)}\approx 4.9\,(m_0-m)$, and at $m>m_0$ 
  this mode is absent. Thus at $m=m_0$ the inner problem has a static solution regular 
  at the horizon and at $x=\sq$, as expected in \cite{BR-Particles}. However, the outer 
  problem has no zero mode at $m_0$. The outer shooting function remains finite,
  $F_{\rm out} (0) \simeq -0.0775$, whereas the outer growing mode shows
  $\kappa_{\rm out}\simeq0.197$. Thus there is no global perturbation mode with linear 
  growth $\Psi \propto t$. More generally, $\kappa_{\rm out}(m)$ is positive and bounded 
  away from zero for all $m<m_3$, so a common eigenvalue $\omega=0$ is impossible 
  in the whole range $0<m<m_3$. The zero mode of the inner sub-problem at $m_0$ marks
  the point where the lower inner branch disappears; the upper branch $\kappa_{\rm in}^{(2)}$
  persists up to $m_3$. On the outer side, the static ($\omega=0$) solution regular at
  $x=\sq$ grows linearly at large $x$ (dashed line in Fig.\,\ref{fig:modes}b) and is therefore
  not an admissible perturbation.

\paragraph{Masses $m>m_3$.} When the horizon is to the right of both transition surfaces, 
   the static region contains only a canonical scalar field. There remains a single sub-problem
   $\cP_{\rm all}$, without transition surfaces that create extra conditions. Its growing 
   mode continues the outer branch: $\kappa=0.08903$, $0.08748$ and $0.07305$ at 
   $m=1.95$, $2.0$ and $2.5$, to be compared with $\kappa_{\rm out}=0.0906$ at $m=1.9$. 
   All black universes with $m>m_3$ are therefore unstable, with growth rates of order $0.1/a$.

\paragraph{Special mass values $m_1$, $m_2$, $m_3$.} At these masses the horizon coincides
   with $\Strans$ or with the throat, and the horizon conditions of Sec.\,\ref{sec:pert} apply:
\begin{itemize}
\item
   $m=m_1$, $x_{\rm hor}=-\sq$. The sub-problem $\cP_{\rm in-}$ disappears together with its range
   of $x$, and there remain two sub-problems, $\cP_{\rm in}$ (starting from $x = -\sq$, with 
   $\Psi \propto \zeta^{s_+}$) and $\cP_{\rm out}$. We find
   $\kappa_{\rm in}^{(1)}=0.609065$ and $\kappa_{\rm in}^{(2)}=2.547950$, which smoothly 
   connect the middle-region modes at $m<m_1$ with the inner modes at $m>m_1$ 
   (cf.\ the values at $m=0.0011$ and $m=0.0013$ given above), and $\kappa_{\rm out}=0.208521$.
   There is no common eigenvalue, and the configuration is stable in the same sense as its
   neighbors.
\item
   $m=m_2$, $x_{\rm hor}=0$ (a black throat). The range of $\cP_{\rm in}$ is $(0,\sq)$ and
   contains no throat. The lower inner mode is $\kappa_{\rm in}^{(1)}=0.020295$, in agreement
   with the linear law $\kappa_{\rm in}^{(1)}\approx 4.9(m_0-m)$, while $\kappa_{\rm out}=0.197685$.
   The upper inner branch passes continuously through $m=m_2$: from both sides it tends to 
   a value close to $A'(0)/2=4/\pi\simeq 1.2732$ (we find $1.2748$ at $m=0.1412$ and $1.2714$ 
   at $m=0.1418$). At this exceptional value $\sigma=1/2$, the exponents $s_\pm=1\pm\sigma$ 
   differ by unity, and the structure of the eigenfunction at $m=m_2$ itself requires a separate 
   treatment. This does not affect the stability conclusion since both inner modes are far from
   $\kappa_{\rm out}$. There is thus no global growing mode at $m=m_2$, and the black throat
   is stable in the same sense as its neighbors.
\item
   $m=m_3$, $x_{\rm hor}=+\sq$. The range of $\cP_{\rm in}$ shrinks to zero, and this problem
   disappears; there remains one problem $\cP_{\rm all}$, starting from the horizon
   coinciding with $\Strans$. Its growing mode $\kappa=0.090078$ continues the outer branch
   (cf.\ $\kappa_{\rm out}=0.0906$ at $m=1.9$ and $\kappa=0.08903$ at $m=1.95$). Since there 
   are no extra conditions, it is a global mode, and the black universe with $m=m_3$ is unstable,
   like all those with $m>m_3$.
\end{itemize}
\begin{table}[t]
\centering
\caption{\small
   Black universes: horizon positions and growing-mode rates of the sub-problems.
   The common eigenvalue at $m_*=0.0995118$ is marked by boldface figures; $m_0=0.1456967$
   is the zero-mode point of the inner problem; for $m<m_1$, $\kappa_{\rm in-}$ and 
   $\kappa_{\rm mid}$ are given; ``---'' means no growing mode. }
\label{tab:bu}  \medskip
\small
\begin{tabular}{lrcccl}
\toprule
$m$ & $x_{\rm hor}$ & $\kappa^{(1)}_{\rm in}$ & $\kappa^{(2)}_{\rm in}$ & $\kappa_{\rm out}$ & remark\\
\midrule
0.0005 & $-5.7946$ & \multicolumn{2}{c}{$\kappa_{\rm in-}=0.23978$; $\kappa_{\rm mid}=0.61262,\,2.55691$} & 0.20857 & $m<m_1$\\
$m_1$ & $-3.8730$ & 0.609065 & 2.547950 & 0.208521 & horizon at $\Strans$\\
0.02 & $-0.9943$ & 0.551465 & 2.3033 & 0.207056 & throat in R-region\\
0.06 & $-0.4409$ & 0.370304 & 1.87415 & 0.203957 & \\
$m_*$ & $-0.1896$ & \textbf{0.200908} & 1.5446 & \textbf{0.200908} & global mode, instability\\
0.12 & $-0.0910$ & 0.115214 & 1.403375 & 0.199332 & \\
$m_2$ & $0$ & 0.020295 & $\approx 1.273$ & 0.197685 & black throat\\
0.145 & $+0.0140$ & 0.003404 & 1.253465 & 0.197415 & no throat in R-region\\
$m_0$ & $+0.0168$ & 0 & 1.2496 & 0.19736 & inner zero mode\\
0.15 & $+0.0335$ & --- & 1.226180 & 0.197032 & \\
0.3 & $+0.5032$ & --- & 0.699179 & 0.185658 & \\
1.0 & $+2.0440$ & --- & 0.214917 & 0.136423 & \\
1.9 & $+3.8411$ & --- & 0.132218 & 0.090587 & \\
$m_3$ & $+3.8730$ & \multicolumn{3}{c}{single problem: $\kappa=0.090078$} &
	horizon at $\Strans$, instability\\
2.0 & $+4.0400$ & \multicolumn{3}{c}{single problem: $\kappa=0.087482$} & 
	$m>m_3$, instability\\
2.5 & $+5.0346$ & \multicolumn{3}{c}{single problem: $\kappa=0.073046$} & 
	$m>m_3$, instability\\
\bottomrule
\end{tabular}
\end{table}

\section{Discussion}\label{sec:concl}

  We have analyzed the linear stability of a family of trapped-ghost wormholes and black 
  universes under spherically symmetric perturbations. The main results are as follows.

\begin{enumerate}
\item 
	For a minimally coupled scalar with an arbitrary kinetic function $h(\phi)$ and potential
	$V(\phi)$, spherical perturbations are governed by the gauge-invariant equation 
	(\ref{master}). Its weight function $G=r^3r''/r'^2$ and potential $V_C$, Eq.\,(\ref{VC}), 
	are expressed through the metric functions. The effective potential of the $\delta\beta=0$ 
	gauge used in \cite{BR-Particles} follows from it according to (\ref{Veff-rel}), and its 
	universal singularities, $2/z^2$ at throats and $-1/(4z^2)$ at transition surfaces, 
	follow entirely from the weight factor.
\item 
	At a throat, Eq.\,(\ref{master}) has an apparent singularity with smooth solutions. 
	The throat-radius modes are thus included without any Darboux transformation, 
	thus avoiding the problems discussed in \cite{BIK-SV}. At $\Strans$ the logarithmic 
	solution is excluded by the regularity requirement, and the remaining regular solution 
	is analytic through the surface.
\item 
	As a result, a global growing mode requires a common eigenvalue of all sub-problems
	separated by transition surfaces. For both symmetric and moderately asymmetric wormhole 
	there is none, although each sub-problem has its own growing modes (except $\cP_{\rm AdS}$),
	and in particular, the breathing mode of the ghost region, $\kappa r_0\simeq 0.355$ at $m=0$). 
	These wormholes are therefore stable under \sph\ \pbs,
	confirming the conjecture of \cite{BR-Particles} that transition surfaces play a stabilizing role,
	in sharp contrast to Ellis-type wormholes with $h\equiv -1$, which are all unstable 
	\cite{GGS09a,BKZ12,BIK-SV}.
\item 
	Black universes with $0< m < m_3$, including the special cases $m=m_1$ (horizon at
	$\Strans$) and $m=m_2$ (a black throat), have a global growing mode only at the special
	isolated value $m = m_*\simeq 0.09951$, the intersection point of the inner and outer
	spectra. At $m_0 \simeq 0.14570$, the inner problem acquires the eigenvalue 
	$\omega=0$, but the outer problem does not, so a linear-growth mode conjectured in 
	\cite{BR-Particles} is not realized. Since the outer eigenvalue remains near $0.2/a$ at 
	$m<0.2$ and does not approach zero at $m < m_3$, no common eigenvalue 
	$\omega=0$ is possible for any $m$ in this range.
\item 
	Black universes with $m\geq m_3$, in which the transition surfaces (and the whole phantom
	region) lie beyond the horizon or, at $m=m_3$, one of them coincides with the horizon,
	are unstable. An observer in the static region then sees an
	ordinary canonical scalar field, and there is no stabilizing mechanism.
\end{enumerate}

  Some further reservations are in order. First, the stability conclusion for configurations
  with transition surfaces in the static region rests on the requirement that perturbations 
  should be finite at the surfaces $\Strans$, as suggested in \cite{BR-Particles}. As noted 
  in Sec.~\ref{sec:bvp}, the time-dependent linear problem degenerates at these surfaces, 
  and the evolution of general initial data across them, as well as possible nonlinear effects, 
  remain to be studied. 
  
  Second, we have considered only the model (\ref{r}) with $n=3$. 
  The structure of the master equation and its singular points is, however, general. The
  qualitative picture (isolated common eigenvalues, instability once the phantom region is 
  hidden beyond the horizon) is expected to hold for other $n$
  (such that $r(x) = (x^2+1)/\sqrt{x^2 +n},\ n > 2$ \cite{BR-Particles}) 
  and for any similar models;  the specific numbers $m_{**}$, $m_*$, $m_0$, $m_3$ are of 
  course model-dependent.
  
  Third, only radial perturbations have been considered; nonradial ones are usually less 
  dangerous for scalar-field configurations \cite{BKZ12}, but they need a separate analysis. 
  Finally, the same approach can be applied to trapped-ghost configurations with electric 
  or magnetic fields \cite{BK15} and to long-throat wormholes \cite{BKor17}, for which
  regularization of $\Veff$ requires repeated Darboux transformations \cite{BR-Particles}.

\subsection*{Acknowledgments}
  
  K.B. is grateful to Milena Skvortsova and Sergei Bolokhov for numerous helpful discussions.
  The work of K.B. was supported in part by the Ministry of Science and Higher Education of the
  Russian Federation, Project FSWU-2026-0010. R.I. gratefully acknowledges support from
  the Ministry of Innovative Development of the Republic of Uzbekistan, 
  Project No. FZ-20200929385.


\end{document}

%% file: preamble.tex
\usepackage{amsfonts,amssymb,cite}
\usepackage{graphicx}

\def\onecol{\onecolumn \mathindent 2em}

\def\noi{\noindent}

\newcommand{\Title}[1]{\noi {{\Large\bf #1}}\\[1ex]}

\def\Aunames#1{\noi{\bf #1}}

\def\Addresses#1{\medskip\noi \protect
	\begin{description}\itemsep -3pt {\it #1} \end{description}}
\def\adr#1#2{\item[${}^{#1}$]{\it #2}}

\newcommand{\Abstract}[1]{\vskip 2mm \begin{center}
        \parbox{16.4cm}{\small\noi #1} \end{center}\medskip}

\def\email#1#2{\footnotetext[#1]{e-mail: #2}\addtocounter{footnote}{1}}

\def\nqq{\hspace*{-2em}}

\def\qq{\qquad}

\def\inch{\hspace*{1in}}

\usepackage{color}

\def\Jl#1#2{#1 {\bf #2},\ }

\def\ApJ#1 {\Jl{Astroph. J.}{#1}}
\def\CQG#1 {\Jl{Class. Quantum Grav.}{#1}}
\def\DAN#1 {\Jl{Dokl. AN SSSR}{#1}}
\def\GC#1 {\Jl{Grav. Cosmol.}{#1}}
\def\GRG#1 {\Jl{Gen. Rel. Grav.}{#1}}
\def\IJMPD#1 {\Jl{Int. J. Mod. Phys. D}{#1}}
\def\JETF#1 {\Jl{Zh. Eksp. Teor. Fiz.}{#1}}
\def\JETP#1 {\Jl{Sov. Phys. JETP}{#1}}
\def\JHEP#1 {\Jl{JHEP}{#1}}
\def\JMP#1 {\Jl{J. Math. Phys.}{#1}}
\def\NPB#1 {\Jl{Nucl. Phys. B}{#1}}
\def\NP#1 {\Jl{Nucl. Phys.}{#1}}
\def\PLA#1 {\Jl{Phys. Lett. A}{#1}}
\def\PLB#1 {\Jl{Phys. Lett. B}{#1}}
\def\PRD#1 {\Jl{Phys. Rev. D}{#1}}
\def\PRL#1 {\Jl{Phys. Rev. Lett.}{#1}}

\def\lal{&&\nqq {}}
\def\eq{Eq.\,}

\def\beq{\begin{equation}}
\def\eeq{\end{equation}}
\def\bear{\begin{eqnarray}}
\def\bearr{\begin{eqnarray} \lal}
\def\ear{\end{eqnarray}}
\def\earn{\nonumber \end{eqnarray}}

\def\nnn{\nonumber\\ \lal }

\def\yyy{\\[5pt] \lal }

\def\tst{\textstyle}

\def\fract#1#2{{\tst\frac{#1}{#2}}}

\def\half{{\fract{1}{2}}}

\def\e{{\,\rm e}}

\def\re{\mathop{\rm Re}\nolimits}

\def\const{{\rm const}}

\def\then{\ \Rightarrow\ }



%% file: _trap_stab-f.bbl
\small
\begin{thebibliography}{99}    \itemsep 1pt

\bibitem{MT88} 
	M.~S.~Morris and K.~S.~Thorne, ``Wormholes in spacetime and their use for
	interstellar travel: A tool for teaching general relativity,'' Am. J. Phys. \textbf{56}, 395 (1988).

\bibitem{HV97} 
	D.~Hochberg and M.~Visser, ``Geometric structure of the generic static traversable
	wormhole throat,'' Phys. Rev. D \textbf{56}, 4745 (1997).

\bibitem{Ellis73} 
	H.~G.~Ellis, ``Ether flow through a drainhole: A particle model in general
	relativity,'' J. Math. Phys. \textbf{14}, 104 (1973).

\bibitem{Br73} 
	K.~A.~Bronnikov, ``Scalar-tensor theory and scalar charge,'' Acta Phys. Polon. B
	\textbf{4}, 251 (1973).

\bibitem{BF06} 
	K.~A.~Bronnikov and J.~C.~Fabris, ``Regular phantom black holes,'' Phys. Rev. Lett.
	\textbf{96}, 251101 (2006); arXiv:gr-qc/0511109.

\bibitem{BMD07} 
	K.~A.~Bronnikov, V.~N.~Melnikov, and H.~Dehnen, ``Regular black holes and black
	universes,'' Gen. Relativ. Gravit. \textbf{39}, 973 (2007); gr-qc/0611022.

\bibitem{SV19}
	A.~Simpson and M.~Visser, ``Black-bounce to traversable wormhole,''
	JCAP \textbf{02}, 042 (2019); arXiv:1812.07114.
  
\bibitem{kb-rahul22}
	K.~A.~Bronnikov and R.~K.~Walia, ``Field sources for Simpson--Visser space-times,''
	Phys. Rev. D \textbf{105}, 044039 (2022); arXiv:2112.13198.

\bibitem{BS10} 
	K.~A.~Bronnikov and S.~V.~Sushkov, ``Trapped ghosts: a new class of wormholes,''
	Class. Quantum Grav. \textbf{27}, 095022 (2010); arXiv:1001.3511.

\bibitem{BD11} 
	K.~A.~Bronnikov and E.~V.~Donskoy, ``Black universes with trapped ghosts,''
	Grav. Cosmol. \textbf{17}, 176 (2011).

\bibitem{BK15}
	K.~A.~Bronnikov and P.~A.~Korolyov, ``Magnetic wormholes and black universes with
	invisible ghosts,'' Grav. Cosmol. \textbf{21}, 157 (2015); arXiv:1503.02956.

\bibitem{BR-Particles} 
	K.~A.~Bronnikov, ``Scalar fields as sources for wormholes and regular black
	holes,'' Particles \textbf{1}, 5 (2018); arXiv:1802.00098.

\bibitem{Br-Lobo17} 
	K.~A.~Bronnikov, ``Trapped ghosts as sources for wormholes and regular black
	holes. The stability problem,'' in \textit{Wormholes, Warp Drives and Energy Conditions}, ed.
	F.~S.~N.~Lobo (Springer, Berlin, 2017), pp.~137--160.

\bibitem{GGS09a} 
	J.~A.~Gonz\'alez, F.~S.~Guzm\'an, and O.~Sarbach, ``Instability of wormholes
	supported by a ghost scalar field. I. Linear stability analysis,'' 
	Class. Quantum Grav. \textbf{26}, 015010 (2009); arXiv:0806.0608.

\bibitem{GGS09c} 
	J.~A.~Gonz\'alez, F.~S.~Guzm\'an, and O.~Sarbach, ``On the instability of charged
	wormholes supported by a ghost scalar field,'' Phys. Rev. D \textbf{80}, 024023 (2009);
	arXiv:0906.0420.

\bibitem{BFZ11} 
	K.~A.~Bronnikov, J.~C.~Fabris, and A.~Zhidenko, ``On the stability of scalar-vacuum
	space-times,'' Eur. Phys. J. C \textbf{71}, 1791 (2011); arXiv:1109.6576.

\bibitem{BKZ12} 
	K.~A.~Bronnikov, R.~A.~Konoplya, and A.~Zhidenko, ``Instabilities of wormholes and
	regular black holes supported by a phantom scalar field,'' 
	Phys. Rev. D \textbf{86}, 024028 (2012); arXiv:1205.2224.
	
\bibitem{BIK-SV} 
	K.~A.~Bronnikov, R.~Ibadov, and J.~Kunz, ``Instabilities of Simpson--Visser black
	bounces sourced by a phantom scalar and nonlinear electrodynamics,'' 
	arXiv:2611.08322.

\bibitem{Darboux1882}
	G.~Darboux, ``On a proposition relative to linear equations,''
	Comptes Rendus Acad. Sci. Paris \textbf{94}, 1456--1459 (1882); arXiv:physics/9908003.

\bibitem{Cooper1995}
	F.~Cooper, A.~Khare, and U.~Sukhatme,
	``Supersymmetry and quantum mechanics,'' Phys.\ Rep.\ \textbf{251}, 267 (1995);
	arXiv:hep-th/9405029.

\bibitem{Glampedakis2017}
	K.~Glampedakis, A.~D.~Johnson, and D.~Kennefick,
	``The Darboux transformation in black hole perturbation theory,''
	Phys. Rev. D \textbf{96}, 024036 (2017); arXiv:1702.06459.

\bibitem{CPS20} 
	F.~Cremona, L.~Pizzocchero, and O.~Sarbach, ``Gauge-invariant spherical linear
	perturbations of wormholes in Einstein gravity minimally coupled to a self-interacting 
	phantom scalar field,'' Phys. Rev. D \textbf{101}, 104061 (2020); arXiv:1911.13103.
	
\bibitem{Dapp18}
	C. Dappiaggi, H. Ferreira, and A. Marta,	
	``Ground states of a Klein-Gordon field with Robin boundary conditions in global 
	anti-de Sitter spacetime,'' Phys. Rev. D {\bf 98}, 025005 (2018); arXiv:1805.03135.

\bibitem{BKor17} K.~A.~Bronnikov and P.~A.~Korolyov, ``On wormholes with long throats and the
stability problem,'' Grav. Cosmol. \textbf{23}, 273 (2017); arXiv:1705.05906.

\end{thebibliography}
